\documentclass[%
reprint, superscriptaddress, amsmath,amssymb, aps,]{revtex4-2}

\usepackage{graphicx}
\usepackage{dcolumn}
\usepackage{bm}
\usepackage{amsmath}
\usepackage{xcolor}
\usepackage{lineno}

\usepackage{xr}

\usepackage{siunitx}
\usepackage{placeins}
\usepackage{float}

\makeatletter
\AtBeginDocument{%
  \let\SM@maketitle\maketitle
  \let\SM@author\author
  \let\SM@affiliation\affiliation
  \let\SM@email\email
  \let\SM@thanks\thanks
  \let\SM@and\and
  \let\SM@abstract\abstract
  \let\SM@endabstract\endabstract
}
\newwrite\SM@auxout
\edef\SM@jobname{\jobname-SM}
\@namedef{SM@rename@FirstPage}{}
\@namedef{SM@rename@LastBibItem}{}
\def\SM@label#1{%
  \@bsphack
  \begingroup
    \let\@bsphack\relax
    \let\@esphack\relax
    \@ifundefined{SM@rename@#1}%
      {\SM@orig@label{#1}\SM@orig@label{SM-#1}}%
      {\SM@orig@label{SM@#1}}%
  \endgroup
  \@esphack}
\def\SM@ltx@label#1{%
  \@bsphack
  \begingroup
    \let\@bsphack\relax
    \let\@esphack\relax
    \SM@orig@ltx@label{#1}\SM@orig@ltx@label{SM-#1}%
  \endgroup
  \@esphack}
\let\SM@orig@NAT@sort@cites\NAT@sort@cites
\def\SM@NAT@sort@cites#1{%
  \let\SM@main@auxout\@auxout
  \let\@auxout\SM@auxout
  \SM@orig@NAT@sort@cites{#1}%
  \let\@auxout\SM@main@auxout}
\def\SM@bibliography@latex#1{%
  \if@filesw
    \immediate\write\SM@auxout{\string\bibdata{#1}}%
    \immediate\write\SM@auxout{\string\bibstyle{\@bibstyle}}%
    \immediate\write\SM@auxout{\string\citation{REVTEX42Control}}%
    \immediate\write\SM@auxout{\string\citation{apsrev42Control}}%
    \immediate\closeout\SM@auxout
    \immediate\write\@auxout{\gdef\string\@extra@binfo{@SM}}%
  \fi
  \ifx\@bibsetup\NAT@bibsetnum
    \def\SM@tempa{\let\@bibsetup\NAT@bibsetnum}%
  \else
    \let\SM@tempa\relax
  \fi
  \def\NAT@bibsetnum##1{%
    \setlength{\topsep}{\z@}%
    \NATx@bibsetnum{\ref{SM@LastBibItem}}}%
  \SM@tempa
  \let\SM@orig@bibnumfmt\bibnumfmt
  \def\bibnumfmt##1{\SM@orig@bibnumfmt{S##1}}%
  \@input@{\SM@jobname.bbl}%
  \if@filesw
    \immediate\write\@auxout{\gdef\string\@extra@binfo{}}%
  \fi}
\newcommand\SupplementalMaterialStart{%
  \close@column
  \clearpage
  \nolinenumbers
  \@booleantrue\force@deferlist@sw
  \let\maketitle\SM@maketitle
  \let\author\SM@author
  \let\affiliation\SM@affiliation
  \let\email\SM@email
  \let\thanks\SM@thanks
  \let\and\SM@and
  \let\abstract\SM@abstract
  \let\endabstract\SM@endabstract
  \frontmatter@init
  \setcounter{section}{0}%
  \setcounter{equation}{0}%
  \renewcommand{\theequation}{S\arabic{equation}}%
  \def\citenumfont##1{S##1}%
  \let\SM@orig@label\label
  \let\label\SM@label
  \let\SM@orig@ltx@label\ltx@label
  \let\ltx@label\SM@ltx@label
  \if@filesw
    \immediate\openout\SM@auxout=\SM@jobname.aux\relax
    \immediate\write\SM@auxout{\string\relax}%
  \fi
  \def\@extra@b@citeb{@SM}%
  \let\NAT@sort@cites\SM@NAT@sort@cites
  \let\bibliography@latex\SM@bibliography@latex
}
\makeatother

\begin{document}
\preprint{APS/123-QED}

\title{Observation of the In-plane Anomalous Nernst Effect}

 \author{Jiachen Zhang}
 \thanks{These authors contributed equally to this work.}
 \affiliation{International Center for Quantum Design of Functional Materials, Hefei National Research Center for Physical Sciences at the Microscale, University of Science and Technology of China, Hefei, Anhui 230026, China}
 \affiliation{Department of Physics, University of Science and Technology of China, Hefei, Anhui 230026, China}

 \author{Kunjie Dai}
 \thanks{These authors contributed equally to this work.}
 \affiliation{International Center for Quantum Design of Functional Materials, Hefei National Research Center for Physical Sciences at the Microscale, University of Science and Technology of China, Hefei, Anhui 230026, China}

 \author{Jinhui Shen}
 \affiliation{Anhui Luxet Infrared Technology Co. Ltd, Hefei, Anhui, China}

 \author{Jiahao Han}
 \affiliation{Center for Science and Innovation in Spintronics, Tohoku University, Sendai 980-8577, Japan}

\author{Yang Gao}
 \affiliation{International Center for Quantum Design of Functional Materials, Hefei National Research Center for Physical Sciences at the Microscale, University of Science and Technology of China, Hefei, Anhui 230026, China}
\affiliation{Department of Physics, University of Science and Technology of China, Hefei, Anhui 230026, China}
 \affiliation{CAS Key Laboratory of Strongly-Coupled Quantum Matter Physics, University of Science and Technology of China, Hefei, Anhui 230026, China}

\author{Qian Niu}
 \affiliation{Department of Physics, University of Science and Technology of China, Hefei, Anhui 230026, China}
 \affiliation{CAS Key Laboratory of Strongly-Coupled Quantum Matter Physics, University of Science and Technology of China, Hefei, Anhui 230026, China}

\author{Zhiyong Qiu}
\affiliation{Key Laboratory of Materials Modification by Laser, Ion, and Electron Beams, Ministry of Education, School of Materials Science and Engineering, Dalian University of Technology, Dalian, 116024, China and Key Laboratory of Energy Materials and Devices, Liaoning Province, School of Materials Science and Engineering, Dalian University of Technology, Dalian, 116024 Liaoning, China}

\author{Lingfei Wang}
 \email{wanglf@ustc.edu.cn}
 \affiliation{International Center for Quantum Design of Functional Materials, Hefei National Research Center for Physical Sciences at the Microscale, University of Science and Technology of China, Hefei, Anhui 230026, China}

\author{Dazhi Hou}
 \email{dazhi@ustc.edu.cn}
 \affiliation{International Center for Quantum Design of Functional Materials, Hefei National Research Center for Physical Sciences at the Microscale, University of Science and Technology of China, Hefei, Anhui 230026, China}
 \affiliation{Department of Physics, University of Science and Technology of China, Hefei, Anhui 230026, China}

\begin{abstract}

The anomalous Nernst effect (ANE) has long required three mutually orthogonal directions for the heat flow, the magnetization, and the induced electric field, a constraint that limits the architecture of transverse thermoelectric devices. We show that this constraint is lifted when the heat-charge conversion plane breaks the symmetries that constrain the relevant off-diagonal elements of the ANE tensor to zero.
Guided by this symmetry analysis, we observe the in-plane ANE in two contrasting platforms whose conversion planes satisfy the required symmetry breaking. Because these conditions are set by sample geometry, our results establish the in-plane ANE as a broadly accessible transport phenomenon that opens a qualitatively new configuration for transverse thermoelectric devices.

\end{abstract}

\maketitle

\setlength\linenumbersep{6pt}



Transverse thermoelectric devices based on the anomalous Nernst effect (ANE) have attracted intense interest as a route to scalable, junction-free waste-heat recovery and heat-flux sensing\cite{RN13,RN10,RN6,RN8,RN12,RN41,RN40}. Their operation, however, is dictated by a rigid geometric constraint inherited from the defining relation $\vec{E}^\mathrm{ANE} = Q\,\mu_0\,\vec{M}\times\nabla T$, where $Q$ is the anomalous Nernst coefficient \cite{RN44,RN13,RN38,RN24,RN43}: 
the ANE-induced thermovoltage must be perpendicular to both temperature gradient $\nabla T$ and magnetization $\vec{M}$.
Existing ANE thermopile architectures have ingeniously exploited this three-dimensional orthogonality through vertical heat flow combined with in-plane magnetization\cite{RN8, RN13, ANE_thermopile_2013, noguchi2024bipolarity, modak2022sm}, yielding remarkable device performance. In these cases, the ANE response to an in-plane temperature gradient requires an out-of-plane magnetization component, while an in-plane magnetization can only respond to an out-of-plane heat flow. An ANE driven by an in-plane magnetization in response to an in-plane temperature gradient---with all three vectors confined to a single plane---has not been observed. Realizing such a fully in-plane geometry would represent a qualitatively new ANE configuration and expand the geometric flexibility of transverse thermoelectric devices.

Whether such a configuration is physically allowed by Onsager reciprocal relations\cite{RN18, RN19}, however, is not obvious from the isotropic form of the ANE relation above. A first hint that it may be permitted comes from recent work on the closely related in-plane anomalous Hall effect (IPAHE), which has shown that the analogous perpendicular-$\vec{M}$ constraint in the anomalous Hall effect is not fundamental: when the symmetries $\mathcal{T}C_{2z}$ and $\mathcal{T}m_z$ are simultaneously broken, an in-plane magnetization can generate a transverse Hall voltage in the conversion plane\cite{RN17,RN9}, as now confirmed in a growing list of materials\cite{RN4,RN5,RN14,RN22,RN7,RN3}. By direct symmetry analogy, an in-plane ANE (IPANE) should also be symmetry-allowed. Yet the existence of IPAHE alone does not guarantee a finite IPANE: the anomalous Hall conductivity is determined by the Berry-curvature integral over all occupied states, whereas the anomalous Nernst conductivity is governed by a much narrower energy window of Berry curvature near the Fermi level \cite{RN32, RN39, science_iron_base, graphene_ane}. A material may therefore exhibit a sizable IPAHE while showing a vanishingly small IPANE, so whether IPANE is robustly observable in real ferromagnets remains an open and nontrivial question.

\begin{figure}
 \includegraphics[width=0.5\textwidth]{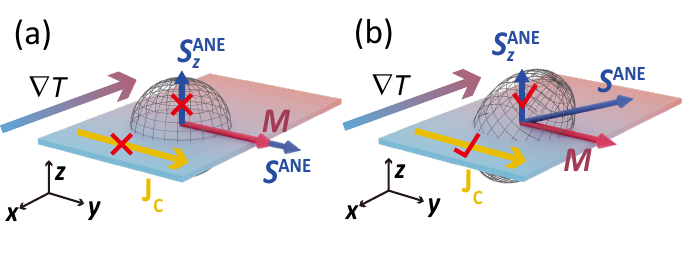} 
 \caption{\label{fig:fig}
(a) Isotropic ANE tensor $Q_{ij}=Q\delta_{ij}$. The ANE vector is collinear with $\vec M$, giving $S_z^{\mathrm{ANE}}=0$ for in-plane magnetization. The sphere illustrates the isotropy of $Q_{ij}$.
(b) Anisotropic dipolar ANE in a noncubic ferromagnet. In the absence of $m_z$, $C_{2z}$, $C_{3z}$, and in-plane $C_3$, $C_4$, and $\bar4$ symmetries, nonzero $Q_{xz}$ or $Q_{yz}$ can yield $S_z^{\mathrm{ANE}}\ne0$ for in-plane $\vec M$. The tensor ellipse illustrates the anisotropy of $Q_{ij}$.
}

 \end{figure}

To address this question, we recast the ANE geometry in a form that makes the symmetry conditions transparent. We introduce the ANE vector $\vec{S}^{\mathrm{ANE}}$, defined as $S^{\mathrm{ANE}}_i = \sum_j Q_{ij}\,\mu_{0} M_{j}$, where $Q_{ij}$ is a real, symmetric second-rank tensor encoding the dipolar anisotropy of the crystal, which may arise from either intrinsic or extrinsic microscopic mechanisms\cite{Ghosh2019, Chanda2022, Ray2026, Wang2026SOM}. In the conventional isotropic picture, $Q_{ij}=Q\delta_{ij}$ forces $\vec{S}^{\mathrm{ANE}}$ to be collinear with $\vec{M}$ (Fig.~1a); an in-plane ($xy$-plane) $\vec{M}$ thus cannot generate an out-of-plane $\vec{S}^{\mathrm{ANE}}$, and the IPANE is strictly forbidden. However, in noncubic ferromagnets with dipolar anisotropy, once symmetry permits nonzero $Q_{xz}$ or $Q_{yz}$, an in-plane $\vec{M}$ can tilt $\vec{S}^{\mathrm{ANE}}$ out of the conversion plane via $S^{\mathrm{ANE}}_{z} = Q_{yz}\,\mu_{0} M_y + Q_{xz}\,\mu_{0} M_x$, activating the IPANE (Fig.~1b). 
By systematically identifying the symmetry operations that force $Q_{yz}$ and $Q_{xz}$ to vanish, we show (see End Matter) that dipolar IPANE in noncubic ferromagnets requires only two simple geometric conditions on the conversion plane: 
 (i) the absence of $m_z$, $C_{2z}$, and $C_{3z}$; and (ii) the absence of any in-plane $C_3$, $C_4$, and $\bar{4}$ axis.

 Crucially, these conditions are set by sample geometry---the film epitaxial orientation or the bulk-crystal cutting plane---rather than by the intrinsic point group of the lattice\cite{RN5,RN20}. Even highly symmetric crystals possessing multiple rotation axes and mirror planes can therefore host IPANE when those symmetries are broken with respect to the chosen conversion plane, implying that IPANE should be a generic, broadly accessible response of noncubic ferromagnetic crystals rather than the privilege of a few low-symmetry materials.

 Guided by this geometric rule, we demonstrate IPANE in two deliberately disparate platforms---epitaxial $\mathrm{La_{2/3}Ca_{1/3}MnO_{3}}$ (LCMO) thin films and bulk hexagonal cobalt single crystals---where the symmetry breaking arises respectively from the epitaxial plane and from a simple choice of crystallographic cutting plane \cite{RN27}.

 \begin{figure}
\includegraphics[width=0.5\textwidth]{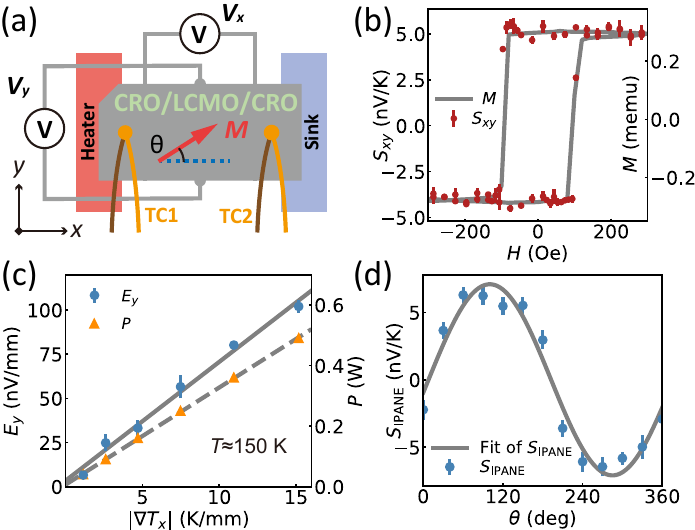} 
\caption{\label{fig:fig2}(a) Schematic of the experimental setup for the rectangular LCMO sample.
(b) Magnetic field dependence of $S_{xy}$. The $H$-odd hysteretic behavior tracks the in-plane magnetization along the $y$ axis (gray line), indicating the presence of IPANE.
(c) Linear dependence of the transverse thermoelectric field $E_y$ on the longitudinal temperature gradient $\nabla T_x$ (solid gray fit). The proportionality between heating power and $\nabla T_x$ (dashed gray fit) confirms the relatively constant thermal conductivity in this regime.
(d) The angular dependence of $S_\mathrm{IPANE}$ exhibits a periodicity of $360^\circ$, consistent with a dipolar-anisotropy origin of the IPANE response.
}
 \end{figure}

 The experimental setup for measuring IPANE in the LCMO film is shown in Fig.~2a. The crystallographic $[001]$ and $[1\bar{1}0]$ directions correspond to the $x$ and $y$ axes, respectively (details of LCMO preparation and characterization are given in the Supplemental Material, Sec.~\ref{SM-sec:growth}). One end of the sample (along the $x$ axis) was anchored to a copper block that served as a heat sink and was mounted on a Physical Property Measurement System (PPMS) puck. The opposite end was attached to a chip resistor powered by fine constantan wires; a constant current was applied to induce stable Joule heating and drive heat flow along the $x$ axis\cite{zzw_Co3Sn2S2, zzw_Mn3Sn}. Both the sample and the heating resistor were suspended to minimize heat loss. Two fine T-type thermocouples were attached to the sample surface to measure the longitudinal temperature difference $\Delta T_x$ and the average sample temperature ($(T_1+T_2)/2$). Additionally, two gold wires were attached to the sample with silver paste to measure the transverse thermovoltage $V_y$.

Figure~2b shows the transverse thermopower coefficient $S_{xy}=-V_y/\Delta T_x$ measured as a function of the magnetic field $H$ applied along the $y$ axis at an average sample temperature of approximately 95~K. The pronounced $H$-odd hysteretic signal (red dots) closely tracks the $M$--$H$ curve measured by SQUID magnetometry (gray line), consistent with an ANE response \cite{permalloy, planar_Nernst, saitoh_Nernst}. The nearly square $M$--$H$ loop of LCMO yields an in-plane remanent magnetization close to its saturation value. We therefore extract $S_{\mathrm{IPANE}}$ as half the difference in $S_{xy}$ between the two opposite remanent states to characterize the magnitude of the IPANE. This procedure removes contributions that are even under magnetization reversal, including the planar Nernst effect (PNE) and anisotropic magneto-Seebeck contributions, as well as magnetization-independent backgrounds. According to Fig.~2b, the magnitude of the IPANE in LCMO at $\sim95$~K is estimated to be $S_{\mathrm{IPANE}}=4.5$~nV/K [see Supplemental Material, Sec.~\ref{SM-sec:extraction} for details].

Notably, two parasitic conventional-ANE channels could contaminate the IPANE signal. The first arises from an out-of-plane tilt of $\vec{M}$ ($M_z\neq0$), which, combined with $\nabla T_x$, would generate a voltage along the $y$ axis (Fig.~\ref{SM-fig:S3}(a)); however, since the out-of-plane direction is a hard axis\cite{dkj_ipahe}, $M_z$ shows no resolvable remanence at zero field (Fig.~\ref{SM-fig:S3}(c)), inconsistent with the $H$-odd hysteresis in Fig.~2b. The second arises from a residual out-of-plane heat leakage. The temperature gradient $\nabla T_z$ acting on $\vec{M}$ along the $y$ axis would produce a conventional-ANE field along the $x$ axis, orthogonal to our $y$-axis probes (Fig.~ \ref{SM-fig:S3}(b))\cite{RN30, RN28}. Moreover, the longitudinal thermopower coefficient shows no clear $H$-odd hysteretic switching (Fig.~\ref{SM-fig:S3}(d)), indicating that the parasitic conventional-ANE contribution from $\nabla T_z$ is negligible. Together, these controls support an in-plane $\vec{M}$ origin for the IPANE, rather than a conventional-ANE induced by an out-of-plane tilt of $\vec{M}$ or by heat leakage.

\begin{figure*}
\includegraphics[width=0.9\textwidth]{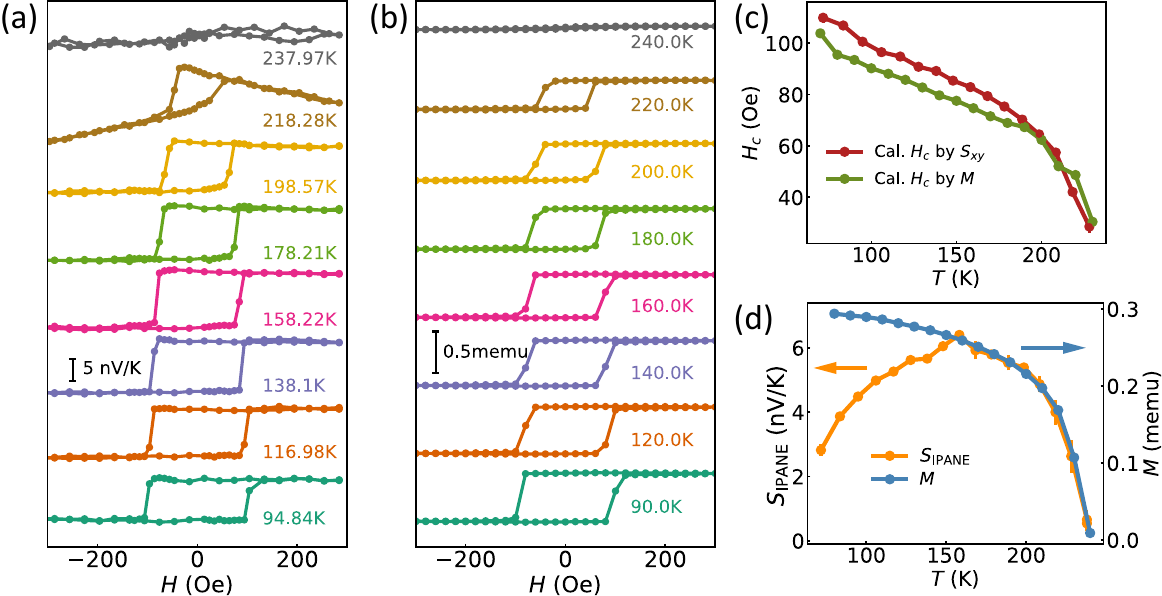}
\caption{\label{fig:fig3}(a) IPANE hysteresis loops of LCMO measured at various temperatures ranging from $\sim$95~K to 240~K. The loops vanish as the system transitions into the paramagnetic state. (b) Corresponding magnetic hysteresis ($M$-$H$) loops measured over the same temperature range. (c) Coercive fields $H_c$ extracted from the transport (a) and magnetic (b) measurements. The agreement between the two datasets confirms the magnetic origin of the IPANE signal. (d) Temperature dependence of $M$ and $S_{\mathrm{IPANE}}$. Analogous to the conventional ANE, $S_{\mathrm{IPANE}}$ increases as $M$ approaches saturation upon cooling, followed by a suppression in the low-temperature regime.
}
\end{figure*}

Figure~2c shows the transverse thermoelectric field $E_y$ as a function of the applied longitudinal temperature gradient $\nabla T_x$. With a maximum power of $0.5\,\mathrm{W}$, the average sample temperature increased by approximately $30\,\mathrm{K}$. Since the measurements were performed near $150\,\mathrm{K}$---a regime where $S_\mathrm{IPANE}$ remains stable at $\sim 6\,\mathrm{nV/K}$ (see Fig.~3d)---the observed response manifests the linear relation intrinsic to the IPANE.

 Figure~2d displays the field angular dependence of $S_\mathrm{IPANE}$ at $\sim 150$~K, with the field angle $\theta$ defined in Fig.~2a. $S_\mathrm{IPANE}$ exhibits a clear $360^\circ$ periodicity, consistent with a dipolar response and distinct from the $180^\circ$ periodicity of the PNE\cite{RN5,planar_Nernst,pne_aa}. The signal is maximized when $\vec{M}$ aligns with the $y$ axis and vanishes when $\vec{M}$ lies along the $x$ axis, as expected: the $C_{2x}$-enforced condition $Q_{xz}=0$ renders $S_z^{\mathrm{ANE}}=Q_{xz}\mu_0M_x=0$ for $\vec{M}\parallel x$. The angular data are well described by a sinusoidal fit (gray curve); the small phase offset from zero likely arises from slight sample misalignment.

\begin{figure*}
\includegraphics[width=0.8\textwidth]{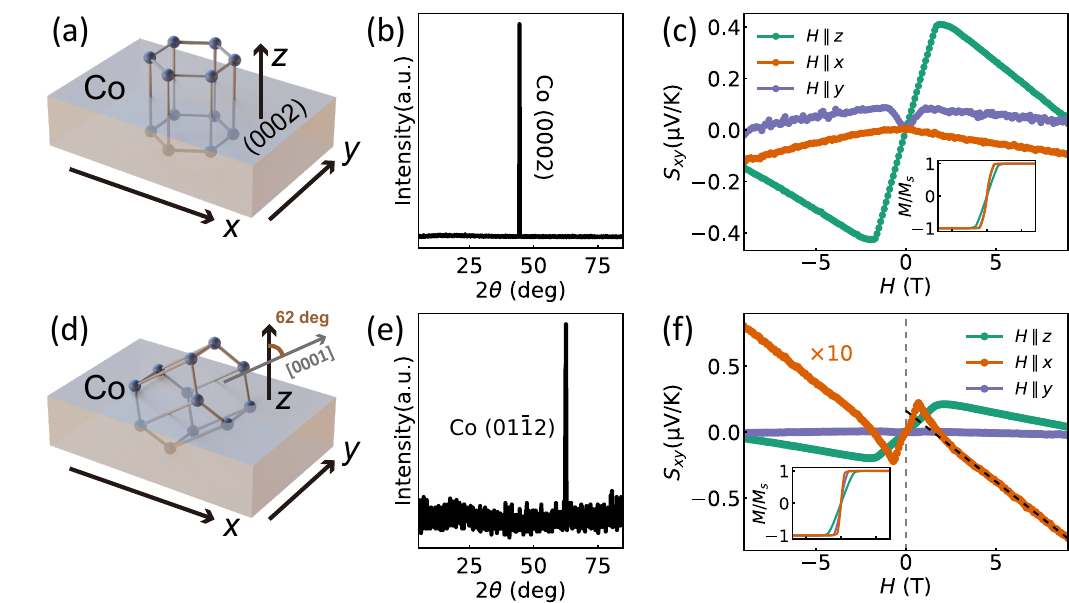}
\caption{\label{fig:fig4}
(a) Schematic illustration of the conversion plane for sample S1. (b) The XRD pattern of the $(0001)$ plane of S1, which coincides with the conversion plane. (c) Magnetic field dependence of $S_{xy}$ for S1. The green dotted line represents the conventional ANE superimposed on the ONE ($H \parallel z$), while in-plane fields ($H \parallel x$ and $H \parallel y$) show no discernible $H$-odd signal. IPANE is forbidden by the mirror symmetry of the $(0001)$ conversion plane ($m_z$). (d) Schematic illustration of the conversion plane for sample S2. (e) The XRD measurement of the $(01\bar12)$ plane of S2, which is tilted by $20^\circ$ relative to the conversion plane. (f) Magnetic field dependence of $S_{xy}$ for S2. An IPANE signal appears for $H\parallel x$ (orange dots), together with an IPONE contribution; the orange trace is multiplied by 10 for clarity. The conversion-plane orientation allows $Q_{xz}\ne0$, whereas the preserved $C_{2y}$ symmetry forces $Q_{yz}=0$ and forbids IPANE for $H\parallel y$ (purple dots).
}
\end{figure*}

Furthermore, we systematically investigate the temperature dependence of the IPANE in the LCMO film. Figures~3a and 3b display the hysteresis loops of $S_{xy}$ and magnetization $M$ measured from 90 to 240~K, respectively. Both loops vanish near 240~K, marking the Curie temperature of the LCMO. The coercive fields extracted from these loops show excellent agreement (Fig.~3c), confirming the in-plane $\vec{M}$ origin of the IPANE signal. The temperature dependence of $S_\mathrm{IPANE}$ and $M$ is presented in Fig.~3d. Below the Curie temperature, the strengthening of magnetic order upon cooling drives an initial increase in $S_\mathrm{IPANE}$. Once the magnetization nears saturation and the electronic structure stabilizes, $S_\mathrm{IPANE}$ attains its maximum. Upon further cooling into the low-temperature regime, $S_{\mathrm{IPANE}}$ decreases, consistent with the behavior expected from the Mott relation~\cite{RN34, RN35, shijing_mott}. 

The ANE was also measured in two cobalt single crystals with different orientations at an average sample temperature of approximately $300~\mathrm{K}$. For Sample~1 (S1), the conversion plane is the $(0001)$ plane, with $x \parallel [01\bar{1}0]$ and $y \parallel [\bar{2}110]$ (Fig.~4a). High crystal quality is confirmed by XRD (Fig.~4b). A heat current is applied along $x$, and the transverse voltage is measured along $y$. As shown in Fig.~4c, a field along $z$ produces an $H$-odd $S_{xy}$ comprising conventional ANE and ordinary Nernst effect (ONE) contributions; the ANE component follows the out-of-plane $M$--$H$ curve (inset). In contrast, no $H$-odd signal is observed for in-plane fields ($H \parallel x$ or $y$). This absence of IPANE is consistent with symmetry, since the $(0001)$ plane is a mirror plane ($m_z$) in hexagonal cobalt, which forbids IPANE.

Sample~2 (S2), shown in Fig.~4d, has a conversion plane tilted by $\sim62^\circ$ from $(0001)$, with $y \parallel [\bar{2}110]$. Its orientation is confirmed via XRD of the adjacent $(01\bar{1}2)$ plane (Fig.~4e). With heat current along $x$ and voltage measured along $y$, an $H$-odd $S_{xy}$ signal is observed for $H \parallel z$, arising from ANE and ONE. Crucially, for $H \parallel x$, an $H$-odd signal is also observed, indicating the presence of the IPANE in cobalt. Since multidomain formation can suppress the net remanence of bulk hcp Co\cite{szmaja2000domains}, we fit the odd-symmetrized $S_{xy}$ in the saturated regime (above 3~T) and obtain $S_\mathrm{IPANE} \approx 0.017~\mu\mathrm{V/K}$ from the zero-field intercept, which is approximately one order of magnitude smaller than the conventional out-of-plane ANE measured in S2 and consistent with an estimate based on the anisotropy of $Q_{ij}$ (Supplemental Material, Sec.~\ref{SM-sec:co-estimate}). Superimposed on the IPANE, a noticeable linear contribution is observed for $H \parallel x$, indicating the presence of the in-plane ordinary Nernst effect (IPONE). This is expected since the symmetry breaking that enables the IPANE simultaneously satisfies the criteria required for the IPONE~\cite{RN9}. Conversely, the $H$-odd signal vanishes for $H \parallel y$ due to the preserved $C_{2y}$ symmetry. The $360^\circ$ angular dependence of the IPANE in S2 (Fig.~\ref{SM-fig:S5}(c)) further supports its dipolar origin. The temperature-dependent measurements reveal a sign reversal near 250~K and a decrease below $100\,\mathrm{K}$ (Fig.~\ref{SM-fig:S6}(b)), consistent with the characteristic suppression of the ANE in the low-temperature regime.

 In this work, we have identified the symmetry requirements for IPANE driven by symmetric dipolar anisotropy in noncubic ferromagnets and, guided by these requirements, observed the effect in epitaxial perovskite-oxide LCMO films and bulk single crystals of elemental hcp Co. These results establish a thermoelectric geometry in which the magnetization, temperature gradient, and transverse electric field lie in the same plane, expanding the configurations available for ANE-based devices. The relevant symmetry constraints depend jointly on the crystal point group and the orientation of the conversion plane. Choosing the crystallographic cut or epitaxial orientation can therefore expose the allowed tensor anisotropy in the measured response, providing a practical route to IPANE across distinct crystal structures and sample forms.

However, a sizable, experimentally measurable amplitude is not guaranteed even when the crystal symmetry and conversion-plane orientation permit IPANE. The magnitude of the measured response depends on the degree of anisotropy in $Q_{ij}$, which is governed by spin-orbit coupling and electronic structure. Moreover, twinning and the formation of multiple magnetic domains can reduce the net IPANE through cancellation between domain contributions. The symmetry criteria guide the selection of materials and conversion planes, while microscopic modeling and domain control provide complementary means of identifying systems with pronounced IPANE.

Beyond LCMO and hcp Co, the symmetry analysis suggests additional routes to IPANE at both lower and higher crystal symmetries. Our experiments concern the symmetric part of $Q_{ij}$. In magnetic crystals with at most one rotation axis and at most one mirror plane (which, if both present, must be mutually perpendicular), an antisymmetric part $Q^{\mathrm{a}}_{ij}=(Q_{ij}-Q_{ji})/2$ is also allowed\cite{prx_liu}. Defining the axial vector $\vec d$ by $Q^{\mathrm{a}}_{ij}=\epsilon_{ijk}d_k$, we obtain

\begin{equation*}
\vec S^{\mathrm{ANE,a}}=\mu_0\vec M\times\vec d,
\end{equation*}

which is the thermoelectric counterpart of the predicted toroidal Hall response. For in-plane magnetization, the toroidal IPANE channel requires a nonzero in-plane component of $\vec d$. Because $\vec d$ is axial, either $C_{nz}$ or $m_z$ forces $d_x=d_y=0$. Both symmetries must therefore be broken, while an in-plane rotation axis is permitted. For example, in the monoclinic magnet $\mathrm{Cr_3Te_4}$, whose point group is $C_{2h}$, $\vec d$ lies along the sole $C_2$ axis, so the toroidal IPANE can be activated when the axis is not perpendicular to the conversion plane.

In contrast, cubic symmetry enforces $Q_{ij}=Q\delta_{ij}$, forbidding dipolar IPANE for any conversion-plane orientation. However, this restriction does not extend to higher multipoles of magnetization. Following the framework established for the anomalous Hall response \cite{prx_liu}, we write the analogous IPANE expansion at fixed magnetization magnitude as

\begin{equation*}
S_z^{\mathrm{ANE}}=\mu_0 (Q_{zi}{M}_i+O_{zijk}{M}_i{M}_j{M}_k+\cdots),
\end{equation*} 

where $O_{zijk}$ is the octupolar coefficient. Higher multipoles enter at progressively higher orders in spin-orbit coupling and obey distinct symmetry constraints. Whereas cubic symmetry makes the rank-two dipole isotropic, it permits a nonzero, anisotropic rank-four octupole. This octupolar channel is the thermoelectric counterpart of the IPAHE observed in Fe(103) and Ni(111) films \cite{RN7}. Verifying octupolar IPANE in cubic ferromagnets remains a promising experimental direction beyond the present study.

\par\smallskip
\noindent
Note added.---During the review process of this work, Yoneda \textit{et al.} reported the IPANE in trigonally distorted (111) $\mathrm{SrRuO_3}$ films on arXiv\cite{yoneda2026ipane}. Its three-fold angular dependence, which differs from the one-fold dipolar response observed here, can be understood by the octupolar contribution of magnetization mentioned in our discussion. The IPANE observed in $\mathrm{SrRuO_3}$ corroborates our analysis and points to the general existence of the IPANE in ferromagnetic materials. 
  
\par\medskip

 \begin{acknowledgments}
The authors thank Prof. Zengwei Zhu and Prof. Xiaokang Li for valuable discussions. This work was supported by the National Key R\&D Program under Grant No. 2022YFA1403502, the National Natural Science Foundation of China (12234017, 12074366, 12374164). D. Hou and Y. Gao were supported by the Fundamental Research Funds for the Central Universities (Grant Nos. WK9990000116, WK2340000102). This work was supported by the USTC Center for Micro- and Nanoscale Research and Fabrication. This work was partially carried out at Instruments Center for Physical Science, University of Science and Technology of China.
\end{acknowledgments}

\bibliography{ref}
 \clearpage

 \section*{\NoCaseChange{End Matter}}

 For the symmetric dipolar tensor $Q_{ij}$, define $\bm q=(Q_{xz},Q_{yz})^T$ and in-plane $\bm M_{\parallel}=(M_x,M_y)^T$. Since
\begin{equation}\label{eq:q_ipane}
S_z^{\mathrm{ANE}}=\mu_0\bm q^T\bm M_{\parallel},
\end{equation}
dipolar IPANE requires $\bm q\neq0$. Under an orthogonal operation $O$, both $\vec S^{\mathrm{ANE}}$ and $\vec M$ transform as axial vectors. Their determinant factors cancel, so $Q'=OQO^T$. Neumann's principle then requires $Q'=Q$ for every symmetry operation.

 \subsection{\NoCaseChange{Mirror symmetry of the conversion plane}}
For the conversion-plane mirror $m_z$,
\begin{equation}\label{eq:mz_rotation_appendix}
O_{m_z}=\operatorname{diag}(1,1,-1), \qquad \bm q'=-\bm q.
\end{equation}
Neumann's principle requires $\bm q'=\bm q$, and hence $\bm q=0$. Therefore, $m_z$ forbids dipolar IPANE.

 \subsection{\NoCaseChange{Rotations about the conversion-plane normal}}
For a rotation $C_{nz}$ through $\phi=2\pi/n$ about $z$,
\begin{equation}\label{eq:Rz}
\bm q'=r(\phi)\bm q,\qquad
r(\phi)=
\begin{pmatrix}
\cos\phi&-\sin\phi\\
\sin\phi& \cos\phi
\end{pmatrix}.
\end{equation}
Invariance gives $[I-r(\phi)]\bm q=0$, while
\begin{equation}\label{eq:Rz_det}
\det[I-r(\phi)]=2(1-\cos\phi).
\end{equation}
This determinant is nonzero for every nontrivial rotation, forcing $\bm q=0$. Thus $C_{2z}$ and $C_{3z}$ forbid dipolar IPANE; $C_{4z}$ and $C_{6z}$ need not be listed separately because they contain $C_{2z}$ or $C_{3z}$ as powers. This proves the normal-axis rotational constraint.

 \subsection{\NoCaseChange{Rotation and rotoinversion axes in the conversion plane}}
Choose $x$ along an in-plane symmetry axis and write
\begin{equation}\label{eq:Q_block}
Q=\begin{pmatrix}Q_{xx}&\bm v^T\\ \bm v&B\end{pmatrix},\quad
\bm v=\begin{pmatrix}Q_{xy}\\Q_{xz}\end{pmatrix},\quad
B=\begin{pmatrix}Q_{yy}&Q_{yz}\\Q_{yz}&Q_{zz}\end{pmatrix}.
\end{equation}
A rotation through $\phi$ about this axis is $R_x(\phi)=\operatorname{diag}[1,r(\phi)]$. The condition $Q=R_xQR_x^T$ reduces to
\begin{equation}\label{eq:Rx_constraints}
\bm v=r(\phi)\bm v,\qquad B=r(\phi)Br^T(\phi).
\end{equation}
For $\phi=2\pi/3$ or $\pi/2$, corresponding to $C_3$ or $C_4$, Eq.~\eqref{eq:Rx_constraints} gives $\bm v=0$ and $B=Q_{\perp}I$. Hence $Q_{xz}=Q_{yz}=0$, eliminating dipolar IPANE. For an in-plane $\bar 4$ axis, $O_{\bar4}=-R_x(\pi/2)$; because $O_{\bar4}QO_{\bar4}^T=R_xQR_x^T$, it imposes the same constraints as $C_4$. Rotating back to an arbitrary in-plane axis $\hat{\bm n}$ yields $Q=Q_{\perp}I+(Q_{\parallel}-Q_{\perp})\hat{\bm n}\hat{\bm n}^T$. Since $n_z=0$, both $Q_{xz}$ and $Q_{yz}$ vanish. Therefore, any in-plane $C_3$, $C_4$, or $\bar4$ axis forbids dipolar IPANE, proving the second constraint.

 \subsection{\NoCaseChange{Magnetization parallel to an in-plane twofold axis}}
An in-plane $C_2$ axis does not prohibit dipolar IPANE for every magnetization direction. Choosing $x$ along this axis gives
\begin{equation}\label{eq:C2x}
R_x(\pi)=\operatorname{diag}(1,-1,-1),\qquad
Q=R_x(\pi)QR_x^T(\pi),
\end{equation}
which requires $Q_{xy}=Q_{xz}=0$ but leaves $Q_{yz}$ unrestricted. For $\vec M=M_x\hat{\bm x}$, however,
\begin{equation}\label{eq:C2x_vanish}
S_z^{\mathrm{ANE}}=\mu_0(Q_{xz}M_x+Q_{yz}M_y)=0.
\end{equation}
Thus an in-plane $C_2$ axis allows dipolar IPANE only for the magnetization component perpendicular to that axis; the signal vanishes when $\vec M$ is parallel to it.

\SupplementalMaterialStart


\title{Supplemental Material for ``Observation of the In-plane Anomalous Nernst Effect''}

 \author{Jiachen Zhang}
 \thanks{These authors contributed equally to this work.}

 \author{Kunjie Dai}
 \thanks{These authors contributed equally to this work.}

 \author{Jinhui Shen}

 \author{Jiahao Han}

 \author{Yang Gao}

 \author{Qian Niu}

\author{Zhiyong Qiu}

 \author{Lingfei Wang}
 \email{wanglf@ustc.edu.cn}

 \author{Dazhi Hou}
 \email{dazhi@ustc.edu.cn}

\maketitle

\setcounter{figure}{0}
\renewcommand{\thefigure}{S\arabic{figure}}

\section{Thin-film growth and structural characterization}\label{sec:growth}
Epitaxial CaRuO$_3$/La$_{2/3}$Ca$_{1/3}$MnO$_3$/CaRuO$_3$
trilayer heterostructures (CRO/LCMO/CRO) were grown on NdGaO$_3$(110)$_\mathrm{O}$
(NGO(110)$_\mathrm{O}$) substrates by pulsed laser deposition using a KrF excimer laser
($\lambda = \SI{248}{nm}$). Prior to deposition, the NGO(110)$_\mathrm{O}$ substrates were
annealed at \SI{1000}{\celsius} for \SI{4}{h} to produce atomically flat surfaces with
single-unit-cell-height terraces. Both the CRO and LCMO layers were deposited at a
substrate temperature of \SI{700}{\celsius} and a laser fluence of \SI{1.8}{J\per\square\cm},
with the oxygen partial pressure ($P_{\mathrm{O}_2}$) set to \SI{7.5}{Pa} for CRO and
\SI{30}{Pa} for LCMO. The growth rate and growth mode were monitored and optimized
in situ by reflection high-energy electron diffraction (RHEED). After deposition, the
heterostructures were annealed in situ for \SI{15}{min} under the growth conditions and
subsequently cooled to room temperature in an oxygen atmosphere of
$P_{\mathrm{O}_2} = \SI{2000}{Pa}$.

\begin{figure}[t]
\centering
\includegraphics[width=\linewidth]{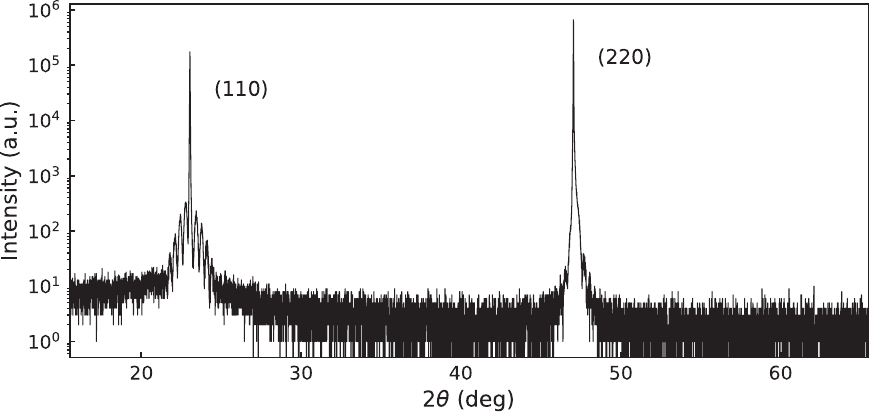}
\caption{\label{fig:S1}
Wide-range $\omega$--$2\theta$ XRD pattern of the CRO/LCMO/CRO heterostructure grown on NGO(110)$_\mathrm{O}$. The scan covers $2\theta = 15^\circ$--$65^\circ$ and shows the (110)$_\mathrm{O}$ and (220)$_\mathrm{O}$ reflections. Interference fringes are particularly well resolved around the (110)$_\mathrm{O}$ reflection.} 
\end{figure}

The wide-range $\omega$--$2\theta$ X-ray diffraction (XRD) pattern in Fig.~\ref{fig:S1} covers $2\theta = 15^\circ$--$65^\circ$. The observed reflections are indexed as (110)$_\mathrm{O}$ and (220)$_\mathrm{O}$ in the orthorhombic setting used for the substrate orientation. No additional reflections attributable to secondary phases are resolved within this scan. These observations are consistent with the intended (110)$_\mathrm{O}$-oriented growth. The pronounced interference fringes around the (110)$_\mathrm{O}$ reflection indicate good film-thickness uniformity and coherent diffraction across the film thickness.

\section{Distinguishing IPANE from PNE and extracting the IPANE signal}\label{sec:extraction}

For in-plane $\nabla T$ and $\mathbf M$, PNE and IPANE can both contribute to the transverse thermovoltage but differ in $M$ parity and angular harmonics. The conventional PNE is the thermoelectric counterpart of the planar Hall effect and originates from the difference between the longitudinal thermopowers parallel and perpendicular to the magnetization, denoted by $S_{\parallel}$ and $S_{\perp}$, respectively~\cite{planar_Nernst,permalloy}. For $\nabla T\parallel x$, its transverse electric field is

\begin{equation}
\begin{aligned}
E_y^{\mathrm{PNE}}
&=\left(S_{\parallel}-S_{\perp}\right)m_xm_y\nabla_xT \\
&=\frac{1}{2}\left(S_{\parallel}-S_{\perp}\right)
\sin(2\phi)\nabla_xT,
\end{aligned}
\label{eq:pne}
\end{equation}

where $\mathbf m$ is the unit vector along $\mathbf M$ and $\phi$ is the in-plane angle of $\mathbf M$ measured from $+x$. Because $m_xm_y$ is invariant under $\mathbf M\rightarrow-\mathbf M$, the PNE is $M$-even and follows a second angular harmonic with $180^\circ$ periodicity.

By contrast, in the same geometry, the IPANE contribution is

\begin{equation}
\begin{aligned}
E_y^{\mathrm{IPANE}}
&=\left(Q_{zx}\mu_0M_x+Q_{zy}\mu_0M_y\right)\nabla_xT \\
&=\mu_0M\left(Q_{zx}\cos\phi+Q_{zy}\sin\phi\right)\nabla_xT.
\end{aligned}
\label{eq:ipane}
\end{equation}

This contribution is linear in $\mathbf M$, so it is $M$-odd and follows a first angular harmonic with $360^\circ$ periodicity.

These reversal symmetries allow $S_{\mathrm{IPANE}}$ to be extracted from the $M$-odd part of $S_{xy}$. Because LCMO exhibits a nearly square $M$--$H$ loop, with the remanent magnetization closely approaching its saturation value at zero field [main-text Fig.~3(b)], the two opposite remanent states directly give

\begin{equation}
S_{\mathrm{IPANE}}
=\frac{S_{xy,+}(H=0)-S_{xy,-}(H=0)}{2}.
\label{eq:lcmo-extraction}
\end{equation}

For otherwise identical thermal conditions, the difference cancels backgrounds that are unchanged between the two remanent states, including PNE and longitudinal Seebeck pickup caused by misalignment of the voltage leads.

The hcp Co crystal shows neither resolvable remanence nor thermoelectric hysteresis. We therefore extract its saturated IPANE response from the high-field behavior of

{
\begin{equation*}
S_{xy}^{\mathrm{odd}}(H)=aH+bM(H).
\end{equation*}
}

Here, $S_{xy}^{\mathrm{odd}}(H)=[S_{xy}(H)-S_{xy}(-H)]/2$, while $aH$ and $bM(H)$ represent the IPONE and IPANE terms, respectively. In the fitted high-field range, $M(H)\simeq\pm M_s$, so each branch is linear in $H$. Extrapolating the two branch fits to $H=0$ removes $aH$. Denoting the resulting intercepts by $S_{xy,\pm}^{\mathrm{fit}}(H=0)$, where $\pm$ labels the positive- and negative-field branches, we obtain

\begin{equation}
\begin{aligned}
S_{\mathrm{IPANE}}
&=\frac{S_{xy,+}^{\mathrm{fit}}(H=0)-S_{xy,-}^{\mathrm{fit}}(H=0)}{2} \\
&=S_{xy,+}^{\mathrm{fit}}(H=0).
\end{aligned}
\label{eq:co-extraction}
\end{equation}
The second equality follows from the antisymmetry of $S_{xy}^{\mathrm{odd}}(H)$; the intercept characterizes the saturated IPANE amplitude. This procedure also applies to LCMO when the applied field is not aligned with the easy axis. 

The extracted $S_{\mathrm{IPANE}}$ exhibits a $360^\circ$ periodic angular dependence for both LCMO and Co(S2), as shown in main-text Fig.~2(d) and Fig.~\ref{fig:S5}(c), respectively, further confirming that the thermoelectric response identified in our experiment originates from IPANE rather than PNE.

\begin{figure}[t]
\centering
\includegraphics[width=\linewidth]{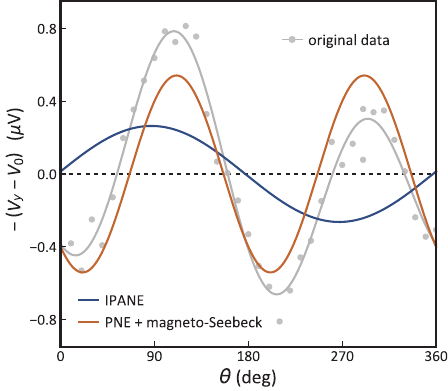}
\caption{\label{fig:S2}
Angular dependence of the transverse thermoelectric voltage in LCMO under an in-plane magnetic field of 2000~Oe, after subtraction of the angle-independent offset $V_0$. Gray symbols show the measured data, and the gray curve shows the combined fit. The blue and orange curves show the $360^\circ$-periodic IPANE and $180^\circ$-periodic PNE plus magneto-Seebeck components, respectively.}
\end{figure}

To compare the PNE and IPANE contributions quantitatively, we measured the angular dependence of the transverse thermoelectric voltage in LCMO at approximately 150~K, with the sample held fixed and a magnetic field of 2000~Oe rotated within the sample plane. This field exceeds the in-plane hard-axis saturation field~\cite{RN27,dkj_ipahe}, ensuring that the magnetization follows the applied field at all angles. The field angle $\theta$ is defined as in main-text Fig.~2(a), and the transverse voltage was recorded directly as a function of $\theta$. After subtracting the angle-independent DC offset $V_0$, the measured voltage contains both $180^\circ$- and $360^\circ$-periodic components, which are separated by fitting the two angular harmonics, as shown in Fig.~\ref{fig:S2}. The first-harmonic IPANE component (blue) is consistent with the angular dependence in main-text Fig.~2(d). The second-harmonic component (orange), associated with PNE and a possible anisotropic magneto-Seebeck contribution picked up through contact misalignment, has approximately twice the amplitude of the IPANE component. Such pickup may also account for the phase offset of the second-harmonic component. 

\section{Exclusion of parasitic effects in LCMO}\label{sec:lcmo-controls}

\begin{figure*}[t]
\centering
\includegraphics[width=\linewidth]{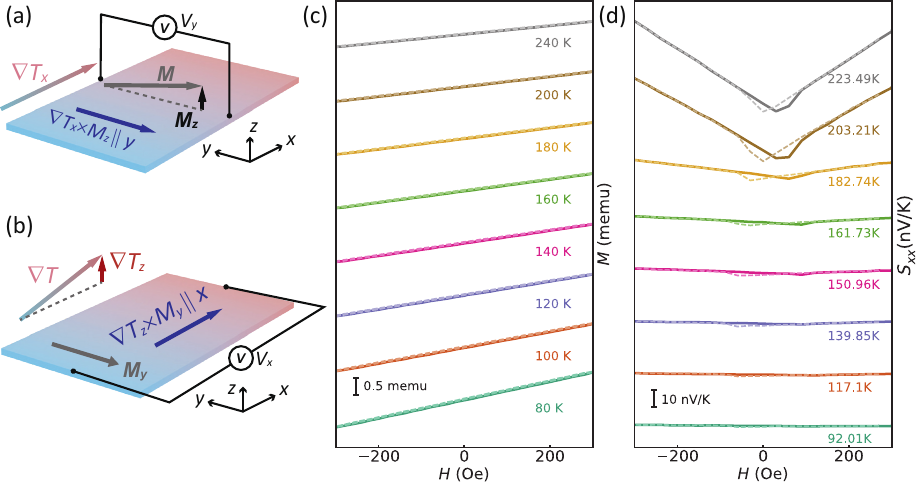}
\caption{\label{fig:S3}
Checks of parasitic conventional-ANE contributions in LCMO. (a) Measurement geometry for a transverse voltage generated by $M_z$ and $\nabla_xT$. (b) Geometry for a longitudinal voltage generated by $M_y$ and a residual $\nabla_zT$. (c) Out-of-plane magnetic-moment curves measured along the hard axis at 80--240~K, with no resolvable remanent moment. (d) Longitudinal thermopower $S_{xx}(H)$ at the indicated temperatures, with no clear $H$-odd hysteretic switching. Curves in (c) and (d) are vertically offset for clarity.}
\end{figure*}

Two conventional-ANE channels could, in principle, contaminate the IPANE measurement. First, a small out-of-plane magnetization $M_z$, caused by field--plane misalignment or spin canting, would combine with $\nabla T_x$ to produce $E_y^{\mathrm{para}}\propto M_z\nabla T_x$. This geometry is illustrated in Fig.~\ref{fig:S3}(a). The corresponding $M_z$--$H$ curves [Fig.~\ref{fig:S3}(c)], measured with $H$ applied along the out-of-plane hard axis of LCMO, show no remanent $M_z$ within the experimental resolution. These data therefore do not support a net remanent out-of-plane moment at zero field as the origin of $S_{\mathrm{IPANE}}$ in LCMO.

Second, a substrate-induced residual $\nabla_zT$ acting on $M_y$ could generate a conventional ANE signal. The corresponding electric field, $E_x^{\mathrm{para}}\propto M_y\nabla_zT$, is directed along $x$ and therefore does not contribute directly to the transverse $y$-axis voltage measured for IPANE. The geometry is shown in Fig.~\ref{fig:S3}(b). To assess possible pickup of this longitudinal voltage by imperfectly aligned transverse contacts, we measured $S_{xx}(H)$, in which it would manifest as an $H$-odd hysteretic component. As shown in Fig.~\ref{fig:S3}(d), no obvious ANE-like switching is observed over the temperature range where IPANE is present, demonstrating that the conventional ANE induced by the residual out-of-plane temperature gradient can be neglected.

\section{Exclusion of parasitic effects in \NoCaseChange{hcp Co}}

\begin{figure*}[t!]
\centering
\includegraphics[width=0.96\textwidth]{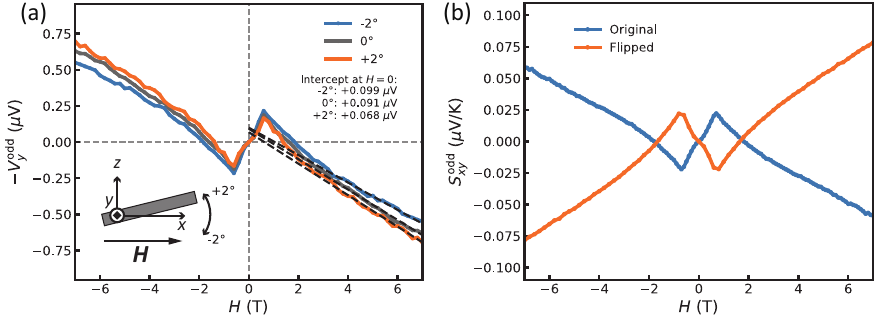}
\caption{\label{fig:S4}
Control measurements excluding parasitic ANE contributions in Co(S2). (a) Field-odd transverse thermovoltage measured with intentional tilts of $-2^\circ$, $0^\circ$, and $+2^\circ$ about $y$. The fitted high-field branches are extrapolated to $H=0$. (b) Field-odd transverse thermopower measured before and after flipping the crystal.}
\end{figure*}

Because $S_{\mathrm{IPANE}}$ in hcp Co is extracted from saturated high-field data, accidental field--plane misalignment could introduce a conventional-ANE contribution that mimics IPANE. We therefore performed an intentional-tilt control at 300~K by tilting Co(S2) by approximately $+2^\circ$ and $-2^\circ$ about $y$ relative to the nominal in-plane-field configuration. Reversing the tilt reverses the out-of-plane field projection and the associated misalignment-induced ANE. Nevertheless, the measured transverse $H$-odd signal retains the same IPANE polarity for both tilt directions [Fig.~\ref{fig:S4}(a)], demonstrating that the conventional ANE from out-of-plane magnetization is not the dominant source of the signal.

A separate crystal-flip control, also performed at 300~K, tests an out-of-plane temperature gradient associated with the sample mounting. In fixed laboratory coordinates, flipping the crystal by $180^\circ$ about $x$ is described by $R_x(\pi)=\mathrm{diag}(1,-1,-1)$, under which
\begin{equation}
\mathbf Q^{\mathrm{flip}}=R_x(\pi)\mathbf Q R_x^{\mathrm T}(\pi).
\label{eq:flip}
\end{equation}
Consequently, $Q_{zx}^{\mathrm{flip}}=-Q_{zx}$, so the intrinsic IPANE term $E_y^{\mathrm{IPANE}}\propto Q_{zx}M_x\nabla_xT$ reverses sign when $M_x$, $\nabla_xT$, and the voltage-lead polarity are held fixed in the laboratory frame. By contrast, a conventional ANE driven by support-induced heat leakage involves $Q_{xx}M_x\nabla_zT$. Since $Q_{xx}^{\mathrm{flip}}=Q_{xx}$, this contribution retains its sign. The sign reversal observed after flipping the crystal [Fig.~\ref{fig:S4}(b)] therefore follows the transformation of the intrinsic IPANE term, indicating that the measured $H$-odd signal is dominated by IPANE rather than by a conventional ANE induced by out-of-plane heat leakage.

\section{Magnitude of IPANE in an \NoCaseChange{hcp Co} single crystal}\label{sec:co-estimate}

The measured IPANE in the high-index plane of hcp Co can be compared with the value expected from the anisotropy of its anomalous Nernst tensor. In the principal-axis basis spanning $[001]$ and the basal-plane $[110]$ direction, $\mathbf Q=\mathrm{diag}(Q_{[001]},Q_{[110]})$. The 300~K values tabulated in the Supplemental Material of Weischenberg \textit{et al.}\cite{weischenberg2013ane}, including intrinsic and side-jump contributions, are $Q_{[001]}=0.96\times10^{-11}~\mathrm{V/(K\,G)}$ and $Q_{[110]}=0.28\times10^{-11}~\mathrm{V/(K\,G)}$ for Co, together with $4\pi M_s=17857~\mathrm{G}$. (The reference uses Gaussian magnetic units, so its tabulated coefficients give the ANE thermopower as $4\pi M_sQ$, corresponding to $\mu_0M_sQ$ in SI.) For the Co(S2) conversion-plane normal tilted by $\theta\simeq62^\circ$ from $[001]$, rotation into the measurement coordinates gives the off-diagonal coefficient, with its sign set by the choice of $x$ and $z$ axes:
\begin{equation}
\begin{aligned}
Q_{zx}&=\left(Q_{[110]}-Q_{[001]}\right)\sin\theta\cos\theta,\\
\left|S_{\mathrm{IPANE}}^{\mathrm{est}}\right|
&=4\pi M_s\left|Q_{zx}\right|\simeq0.050~\mu\mathrm{V/K}.
\end{aligned}
\label{eq:co-estimate}
\end{equation}
This estimate is approximately three times the measured value of $0.017~\mu\mathrm{V/K}$ but has the same order of magnitude, supporting the interpretation that Co IPANE originates from tensor anisotropy and geometric projection.

\onecolumngrid
\section{Angular and temperature dependences of IPANE in \NoCaseChange{hcp Co}}\label{sec:co-dependences}

\begin{figure}[H]
\centering
\includegraphics[width=0.72\linewidth]{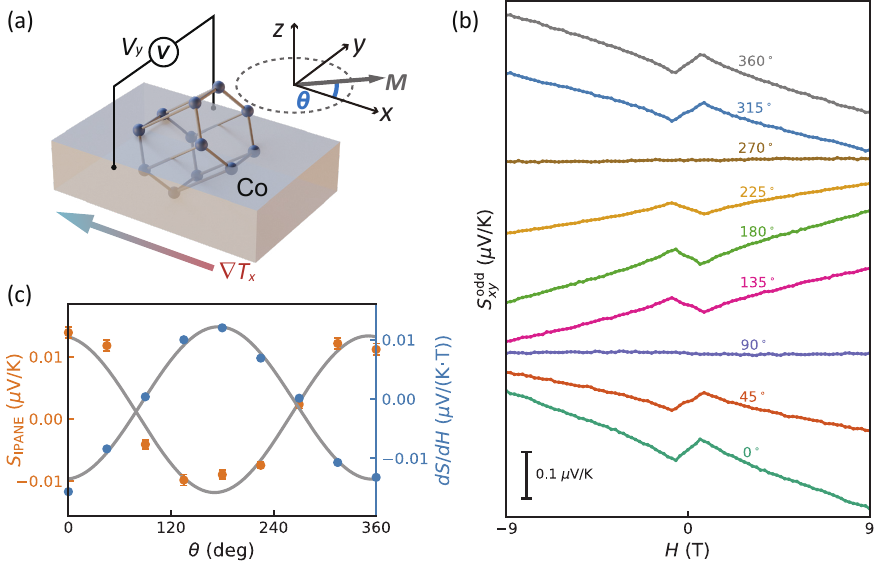}
\caption{\label{fig:S5}
Angular dependence of the in-plane Nernst response in Co(S2). (a) Measurement geometry and definition of the in-plane field angle $\theta$. (b) Field-odd transverse thermopower $S_{xy}^{\mathrm{odd}}(H)$ at selected angles. Curves are vertically offset for clarity. (c) Extracted IPANE amplitude (orange, left axis) and field-linear IPONE slope (blue, right axis); gray curves show first-harmonic fits.}
\end{figure}

For the angular measurements performed at 300~K, $\theta$ denotes the in-plane magnetic-field angle measured from $+x$, as shown in Fig.~\ref{fig:S5}(a). Figure~\ref{fig:S5}(b) shows the field-odd transverse thermopower at selected angles. At each angle, the field-saturating intercept gives $S_{\mathrm{IPANE}}(\theta)$, while the field-linear slope $dS_{xy}^{\mathrm{odd}}/dH$ gives the IPONE coefficient. Their angular dependences are plotted in Fig.~\ref{fig:S5}(c); both exhibit $360^\circ$ periodicity, consistent with the expected angular dependence of the dipolar IPANE and IPONE responses.

\begin{figure}[H]
\centering
\includegraphics[width=0.80\linewidth]{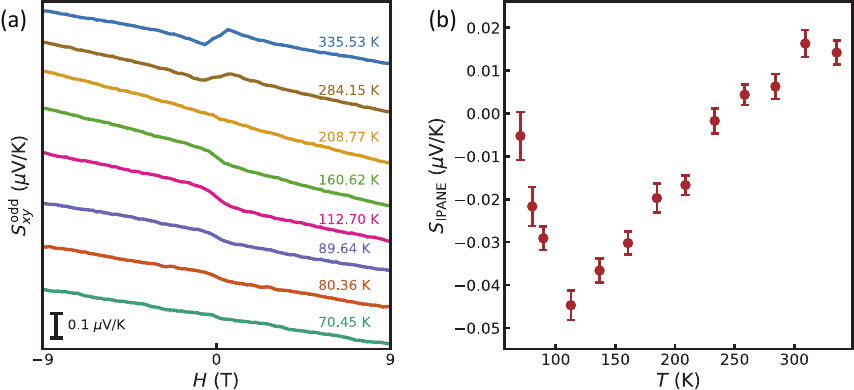}
\caption{\label{fig:S6}
Temperature dependence of the in-plane Nernst response in Co(S2). (a) Transverse thermopower $S_{xy}(H)$ at the indicated temperatures. Curves are vertically offset for clarity. (b) IPANE amplitude extracted from the saturated-branch intercepts using Eq.~\eqref{eq:co-extraction}. The signal reverses sign near 250~K, reaches a negative minimum near 110~K, and then decreases in magnitude upon further cooling.}
\end{figure}

\newpage
Figure~\ref{fig:S6}(a) shows the transverse thermopower of Co(S2) at selected temperatures. Applying the same high-field extraction procedure gives the temperature dependence of $S_{\mathrm{IPANE}}$ in Fig.~\ref{fig:S6}(b). The signal is positive at high temperatures and changes sign near 250~K. Upon further cooling, it reaches a negative minimum of approximately $-0.045~\mu$V/K near 110~K, followed by a decrease in magnitude, similar to the low-temperature suppression of the conventional ANE.

\FloatBarrier
\bibliography{ref}

\begin{thebibliography}{5}%
\makeatletter
\providecommand \@ifxundefined [1]{%
 \@ifx{#1\undefined}
}%
\providecommand \@ifnum [1]{%
 \ifnum #1\expandafter \@firstoftwo
 \else \expandafter \@secondoftwo
 \fi
}%
\providecommand \@ifx [1]{%
 \ifx #1\expandafter \@firstoftwo
 \else \expandafter \@secondoftwo
 \fi
}%
\providecommand \natexlab [1]{#1}%
\providecommand \enquote  [1]{``#1''}%
\providecommand \bibnamefont  [1]{#1}%
\providecommand \bibfnamefont [1]{#1}%
\providecommand \citenamefont [1]{#1}%
\providecommand \href@noop [0]{\@secondoftwo}%
\providecommand \href [0]{\begingroup \@sanitize@url \@href}%
\providecommand \@href[1]{\@@startlink{#1}\@@href}%
\providecommand \@@href[1]{\endgroup#1\@@endlink}%
\providecommand \@sanitize@url [0]{\catcode `\\12\catcode `\$12\catcode `\&12\catcode `\#12\catcode `\^12\catcode `\_12\catcode `\%12\relax}%
\providecommand \@@startlink[1]{}%
\providecommand \@@endlink[0]{}%
\providecommand \url  [0]{\begingroup\@sanitize@url \@url }%
\providecommand \@url [1]{\endgroup\@href {#1}{\urlprefix }}%
\providecommand \urlprefix  [0]{URL }%
\providecommand \Eprint [0]{\href }%
\providecommand \doibase [0]{https://doi.org/}%
\providecommand \selectlanguage [0]{\@gobble}%
\providecommand \bibinfo  [0]{\@secondoftwo}%
\providecommand \bibfield  [0]{\@secondoftwo}%
\providecommand \translation [1]{[#1]}%
\providecommand \BibitemOpen [0]{}%
\providecommand \bibitemStop [0]{}%
\providecommand \bibitemNoStop [0]{.\EOS\space}%
\providecommand \EOS [0]{\spacefactor3000\relax}%
\providecommand \BibitemShut  [1]{\csname bibitem#1\endcsname}%
\let\auto@bib@innerbib\@empty
\bibitem [{\citenamefont {Pu}\ \emph {et~al.}(2006)\citenamefont {Pu}, \citenamefont {Johnston-Halperin}, \citenamefont {Awschalom},\ and\ \citenamefont {Shi}}]{planar_Nernst}%
  \BibitemOpen
  \bibfield  {author} {\bibinfo {author} {\bibfnamefont {Y.}~\bibnamefont {Pu}}, \bibinfo {author} {\bibfnamefont {E.}~\bibnamefont {Johnston-Halperin}}, \bibinfo {author} {\bibfnamefont {D.~D.}\ \bibnamefont {Awschalom}},\ and\ \bibinfo {author} {\bibfnamefont {J.}~\bibnamefont {Shi}},\ }\bibfield  {title} {\bibinfo {title} {Anisotropic thermopower and planar {Nernst} effect in $\mathrm{Ga}_{1-x}\mathrm{Mn}_{x}\mathrm{As}$ ferromagnetic semiconductors},\ }\href@noop {} {\bibfield  {journal} {\bibinfo  {journal} {Phys. Rev. Lett.}\ }\textbf {\bibinfo {volume} {97}},\ \bibinfo {pages} {036601} (\bibinfo {year} {2006})}\BibitemShut {NoStop}%
\bibitem [{\citenamefont {Avery}\ \emph {et~al.}(2012)\citenamefont {Avery}, \citenamefont {Pufall},\ and\ \citenamefont {Zink}}]{permalloy}%
  \BibitemOpen
  \bibfield  {author} {\bibinfo {author} {\bibfnamefont {A.~D.}\ \bibnamefont {Avery}}, \bibinfo {author} {\bibfnamefont {M.~R.}\ \bibnamefont {Pufall}},\ and\ \bibinfo {author} {\bibfnamefont {B.~L.}\ \bibnamefont {Zink}},\ }\bibfield  {title} {\bibinfo {title} {Observation of the planar {Nernst} effect in permalloy and nickel thin films with in-plane thermal gradients},\ }\href@noop {} {\bibfield  {journal} {\bibinfo  {journal} {Phys. Rev. Lett.}\ }\textbf {\bibinfo {volume} {109}},\ \bibinfo {pages} {196602} (\bibinfo {year} {2012})}\BibitemShut {NoStop}%
\bibitem [{\citenamefont {Chen}\ \emph {et~al.}(2013)\citenamefont {Chen}, \citenamefont {Chen}, \citenamefont {Tan}, \citenamefont {Xu}, \citenamefont {Xuan}, \citenamefont {Guo}, \citenamefont {Jin},\ and\ \citenamefont {Wu}}]{RN27}%
  \BibitemOpen
  \bibfield  {author} {\bibinfo {author} {\bibfnamefont {P.~F.}\ \bibnamefont {Chen}}, \bibinfo {author} {\bibfnamefont {B.~B.}\ \bibnamefont {Chen}}, \bibinfo {author} {\bibfnamefont {X.~L.}\ \bibnamefont {Tan}}, \bibinfo {author} {\bibfnamefont {H.~R.}\ \bibnamefont {Xu}}, \bibinfo {author} {\bibfnamefont {X.~F.}\ \bibnamefont {Xuan}}, \bibinfo {author} {\bibfnamefont {Z.}~\bibnamefont {Guo}}, \bibinfo {author} {\bibfnamefont {F.}~\bibnamefont {Jin}},\ and\ \bibinfo {author} {\bibfnamefont {W.~B.}\ \bibnamefont {Wu}},\ }\bibfield  {title} {\bibinfo {title} {High-{$T_C$} ferromagnetic order in {CaRuO$_3$}/{La$_{2/3}$Ca$_{1/3}$MnO$_3$} superlattices},\ }\href@noop {} {\bibfield  {journal} {\bibinfo  {journal} {Appl. Phys. Lett.}\ }\textbf {\bibinfo {volume} {103}} (\bibinfo {year} {2013})}\BibitemShut {NoStop}%
\bibitem [{\citenamefont {Dai}\ \emph {et~al.}(2026)\citenamefont {Dai}, \citenamefont {Wang}, \citenamefont {Wu}, \citenamefont {Jin}, \citenamefont {Hua}, \citenamefont {Liu}, \citenamefont {Lu}, \citenamefont {Zhang}, \citenamefont {Zhao}, \citenamefont {Yang}, \citenamefont {Liu}, \citenamefont {Ye}, \citenamefont {Lv}, \citenamefont {Liang}, \citenamefont {Wang}, \citenamefont {Hou}, \citenamefont {Gao}, \citenamefont {Shen}, \citenamefont {Tao}, \citenamefont {Si}, \citenamefont {Wu},\ and\ \citenamefont {Wang}}]{dkj_ipahe}%
  \BibitemOpen
  \bibfield  {author} {\bibinfo {author} {\bibfnamefont {K.}~\bibnamefont {Dai}}, \bibinfo {author} {\bibfnamefont {Z.}~\bibnamefont {Wang}}, \bibinfo {author} {\bibfnamefont {W.}~\bibnamefont {Wu}}, \bibinfo {author} {\bibfnamefont {F.}~\bibnamefont {Jin}}, \bibinfo {author} {\bibfnamefont {E.}~\bibnamefont {Hua}}, \bibinfo {author} {\bibfnamefont {N.}~\bibnamefont {Liu}}, \bibinfo {author} {\bibfnamefont {J.}~\bibnamefont {Lu}}, \bibinfo {author} {\bibfnamefont {J.}~\bibnamefont {Zhang}}, \bibinfo {author} {\bibfnamefont {Y.}~\bibnamefont {Zhao}}, \bibinfo {author} {\bibfnamefont {L.}~\bibnamefont {Yang}}, \bibinfo {author} {\bibfnamefont {K.}~\bibnamefont {Liu}}, \bibinfo {author} {\bibfnamefont {H.}~\bibnamefont {Ye}}, \bibinfo {author} {\bibfnamefont {Q.}~\bibnamefont {Lv}}, \bibinfo {author} {\bibfnamefont {Z.}~\bibnamefont {Liang}}, \bibinfo {author} {\bibfnamefont {A.}~\bibnamefont {Wang}}, \bibinfo {author} {\bibfnamefont {D.}~\bibnamefont {Hou}}, \bibinfo {author} {\bibfnamefont {Y.}~\bibnamefont {Gao}}, \bibinfo {author} {\bibfnamefont {S.}~\bibnamefont {Shen}}, \bibinfo {author} {\bibfnamefont {J.}~\bibnamefont {Tao}}, \bibinfo {author} {\bibfnamefont {L.}~\bibnamefont {Si}}, \bibinfo {author} {\bibfnamefont {W.}~\bibnamefont {Wu}},\ and\ \bibinfo {author} {\bibfnamefont {L.}~\bibnamefont {Wang}},\ }\bibfield  {title} {\bibinfo {title} {Symmetry-engineered and electrically tunable in-plane anomalous {Hall} effect in oxide heterostructures},\ }\href {https://arxiv.org/abs/2601.05462} {\bibfield  {journal} {\bibinfo  {journal} {\texttt{arXiv}}\ } (\bibinfo {year} {2026})}\BibitemShut {NoStop}%
\bibitem [{\citenamefont {Weischenberg}\ \emph {et~al.}(2013)\citenamefont {Weischenberg}, \citenamefont {Freimuth}, \citenamefont {Bl{\"u}gel},\ and\ \citenamefont {Mokrousov}}]{weischenberg2013ane}%
  \BibitemOpen
  \bibfield  {author} {\bibinfo {author} {\bibfnamefont {J.}~\bibnamefont {Weischenberg}}, \bibinfo {author} {\bibfnamefont {F.}~\bibnamefont {Freimuth}}, \bibinfo {author} {\bibfnamefont {S.}~\bibnamefont {Bl{\"u}gel}},\ and\ \bibinfo {author} {\bibfnamefont {Y.}~\bibnamefont {Mokrousov}},\ }\bibfield  {title} {\bibinfo {title} {Scattering-independent anomalous {Nernst} effect in ferromagnets},\ }\href {https://doi.org/10.1103/PhysRevB.87.060406} {\bibfield  {journal} {\bibinfo  {journal} {Phys. Rev. B}\ }\textbf {\bibinfo {volume} {87}},\ \bibinfo {pages} {060406(R)} (\bibinfo {year} {2013})}\BibitemShut {NoStop}%
\end{thebibliography}%


\begin{thebibliography}{49}%
\makeatletter
\providecommand \@ifxundefined [1]{%
 \@ifx{#1\undefined}
}%
\providecommand \@ifnum [1]{%
 \ifnum #1\expandafter \@firstoftwo
 \else \expandafter \@secondoftwo
 \fi
}%
\providecommand \@ifx [1]{%
 \ifx #1\expandafter \@firstoftwo
 \else \expandafter \@secondoftwo
 \fi
}%
\providecommand \natexlab [1]{#1}%
\providecommand \enquote  [1]{``#1''}%
\providecommand \bibnamefont  [1]{#1}%
\providecommand \bibfnamefont [1]{#1}%
\providecommand \citenamefont [1]{#1}%
\providecommand \href@noop [0]{\@secondoftwo}%
\providecommand \href [0]{\begingroup \@sanitize@url \@href}%
\providecommand \@href[1]{\@@startlink{#1}\@@href}%
\providecommand \@@href[1]{\endgroup#1\@@endlink}%
\providecommand \@sanitize@url [0]{\catcode `\\12\catcode `\$12\catcode `\&12\catcode `\#12\catcode `\^12\catcode `\_12\catcode `\%12\relax}%
\providecommand \@@startlink[1]{}%
\providecommand \@@endlink[0]{}%
\providecommand \url  [0]{\begingroup\@sanitize@url \@url }%
\providecommand \@url [1]{\endgroup\@href {#1}{\urlprefix }}%
\providecommand \urlprefix  [0]{URL }%
\providecommand \Eprint [0]{\href }%
\providecommand \doibase [0]{https://doi.org/}%
\providecommand \selectlanguage [0]{\@gobble}%
\providecommand \bibinfo  [0]{\@secondoftwo}%
\providecommand \bibfield  [0]{\@secondoftwo}%
\providecommand \translation [1]{[#1]}%
\providecommand \BibitemOpen [0]{}%
\providecommand \bibitemStop [0]{}%
\providecommand \bibitemNoStop [0]{.\EOS\space}%
\providecommand \EOS [0]{\spacefactor3000\relax}%
\providecommand \BibitemShut  [1]{\csname bibitem#1\endcsname}%
\let\auto@bib@innerbib\@empty
\bibitem [{\citenamefont {Mizuguchi}\ and\ \citenamefont {Nakatsuji}(2019)}]{RN13}%
  \BibitemOpen
  \bibfield  {author} {\bibinfo {author} {\bibfnamefont {M.}~\bibnamefont {Mizuguchi}}\ and\ \bibinfo {author} {\bibfnamefont {S.}~\bibnamefont {Nakatsuji}},\ }\bibfield  {title} {\bibinfo {title} {Energy-harvesting materials based on the anomalous {Nernst} effect},\ }\href@noop {} {\bibfield  {journal} {\bibinfo  {journal} {Sci. Technol. Adv. Mater.}\ }\textbf {\bibinfo {volume} {20}},\ \bibinfo {pages} {262} (\bibinfo {year} {2019})}\BibitemShut {NoStop}%
\bibitem [{\citenamefont {Lopez-Polin}\ \emph {et~al.}(2022)\citenamefont {Lopez-Polin}, \citenamefont {Aramberri}, \citenamefont {Marques-Marchan}, \citenamefont {Weintrub}, \citenamefont {Bolotin}, \citenamefont {Cerda},\ and\ \citenamefont {Asenjo}}]{RN10}%
  \BibitemOpen
  \bibfield  {author} {\bibinfo {author} {\bibfnamefont {G.}~\bibnamefont {Lopez-Polin}}, \bibinfo {author} {\bibfnamefont {H.}~\bibnamefont {Aramberri}}, \bibinfo {author} {\bibfnamefont {J.}~\bibnamefont {Marques-Marchan}}, \bibinfo {author} {\bibfnamefont {B.~I.}\ \bibnamefont {Weintrub}}, \bibinfo {author} {\bibfnamefont {K.~I.}\ \bibnamefont {Bolotin}}, \bibinfo {author} {\bibfnamefont {J.~I.}\ \bibnamefont {Cerda}},\ and\ \bibinfo {author} {\bibfnamefont {A.}~\bibnamefont {Asenjo}},\ }\bibfield  {title} {\bibinfo {title} {High-power-density energy-harvesting devices based on the anomalous {Nernst} effect of {Co/Pt} magnetic multilayers},\ }\href@noop {} {\bibfield  {journal} {\bibinfo  {journal} {ACS Appl. Energ. Mater.}\ }\textbf {\bibinfo {volume} {5}},\ \bibinfo {pages} {11835} (\bibinfo {year} {2022})}\BibitemShut {NoStop}%
\bibitem [{\citenamefont {Hirai}\ \emph {et~al.}(2024)\citenamefont {Hirai}, \citenamefont {Ando}, \citenamefont {Sepehri-Amin},\ and\ \citenamefont {ichi Uchida}}]{RN6}%
  \BibitemOpen
  \bibfield  {author} {\bibinfo {author} {\bibfnamefont {T.}~\bibnamefont {Hirai}}, \bibinfo {author} {\bibfnamefont {F.}~\bibnamefont {Ando}}, \bibinfo {author} {\bibfnamefont {H.}~\bibnamefont {Sepehri-Amin}},\ and\ \bibinfo {author} {\bibfnamefont {K.}~\bibnamefont {ichi Uchida}},\ }\bibfield  {title} {\bibinfo {title} {Hybridizing anomalous {Nernst} effect in artificially tilted multilayer based on magnetic topological material},\ }\href@noop {} {\bibfield  {journal} {\bibinfo  {journal} {Nat. Commun.}\ }\textbf {\bibinfo {volume} {15}},\ \bibinfo {pages} {9643} (\bibinfo {year} {2024})}\BibitemShut {NoStop}%
\bibitem [{\citenamefont {Tanaka}\ \emph {et~al.}(2023)\citenamefont {Tanaka}, \citenamefont {Higo}, \citenamefont {Uesugi}, \citenamefont {Yamagata}, \citenamefont {Nakanishi}, \citenamefont {Machinaga},\ and\ \citenamefont {Nakatsuji}}]{RN8}%
  \BibitemOpen
  \bibfield  {author} {\bibinfo {author} {\bibfnamefont {H.}~\bibnamefont {Tanaka}}, \bibinfo {author} {\bibfnamefont {T.}~\bibnamefont {Higo}}, \bibinfo {author} {\bibfnamefont {R.}~\bibnamefont {Uesugi}}, \bibinfo {author} {\bibfnamefont {K.}~\bibnamefont {Yamagata}}, \bibinfo {author} {\bibfnamefont {Y.}~\bibnamefont {Nakanishi}}, \bibinfo {author} {\bibfnamefont {H.}~\bibnamefont {Machinaga}},\ and\ \bibinfo {author} {\bibfnamefont {S.}~\bibnamefont {Nakatsuji}},\ }\bibfield  {title} {\bibinfo {title} {Roll-to-roll printing of anomalous {Nernst} thermopile for direct sensing of perpendicular heat flux},\ }\href@noop {} {\bibfield  {journal} {\bibinfo  {journal} {Adv. Mater.}\ }\textbf {\bibinfo {volume} {35}},\ \bibinfo {pages} {2303416} (\bibinfo {year} {2023})}\BibitemShut {NoStop}%
\bibitem [{\citenamefont {Zhou}\ and\ \citenamefont {Sakuraba}(2020)}]{RN12}%
  \BibitemOpen
  \bibfield  {author} {\bibinfo {author} {\bibfnamefont {W.}~\bibnamefont {Zhou}}\ and\ \bibinfo {author} {\bibfnamefont {Y.}~\bibnamefont {Sakuraba}},\ }\bibfield  {title} {\bibinfo {title} {Heat flux sensing by anomalous {Nernst} effect in {Fe-Al} thin films on a flexible substrate},\ }\href@noop {} {\bibfield  {journal} {\bibinfo  {journal} {Appl. Phys. Express}\ }\textbf {\bibinfo {volume} {13}},\ \bibinfo {pages} {043001} (\bibinfo {year} {2020})}\BibitemShut {NoStop}%
\bibitem [{\citenamefont {Sakai}\ \emph {et~al.}(2020)\citenamefont {Sakai}, \citenamefont {Minami}, \citenamefont {Koretsune}, \citenamefont {Chen}, \citenamefont {Higo}, \citenamefont {Wang}, \citenamefont {Nomoto}, \citenamefont {Hirayama}, \citenamefont {Miwa}, \citenamefont {Nishio-Hamane}, \citenamefont {Ishii}, \citenamefont {Arita},\ and\ \citenamefont {Nakatsuji}}]{RN41}%
  \BibitemOpen
  \bibfield  {author} {\bibinfo {author} {\bibfnamefont {A.}~\bibnamefont {Sakai}}, \bibinfo {author} {\bibfnamefont {S.}~\bibnamefont {Minami}}, \bibinfo {author} {\bibfnamefont {T.}~\bibnamefont {Koretsune}}, \bibinfo {author} {\bibfnamefont {T.}~\bibnamefont {Chen}}, \bibinfo {author} {\bibfnamefont {T.}~\bibnamefont {Higo}}, \bibinfo {author} {\bibfnamefont {Y.}~\bibnamefont {Wang}}, \bibinfo {author} {\bibfnamefont {T.}~\bibnamefont {Nomoto}}, \bibinfo {author} {\bibfnamefont {M.}~\bibnamefont {Hirayama}}, \bibinfo {author} {\bibfnamefont {S.}~\bibnamefont {Miwa}}, \bibinfo {author} {\bibfnamefont {D.}~\bibnamefont {Nishio-Hamane}}, \bibinfo {author} {\bibfnamefont {F.}~\bibnamefont {Ishii}}, \bibinfo {author} {\bibfnamefont {R.}~\bibnamefont {Arita}},\ and\ \bibinfo {author} {\bibfnamefont {S.}~\bibnamefont {Nakatsuji}},\ }\bibfield  {title} {\bibinfo {title} {Iron-based binary ferromagnets for transverse thermoelectric conversion},\ }\href@noop {} {\bibfield  {journal} {\bibinfo  {journal} {Nature}\ }\textbf {\bibinfo {volume} {581}},\ \bibinfo {pages} {53} (\bibinfo {year} {2020})}\BibitemShut {NoStop}%
\bibitem [{\citenamefont {Pan}\ \emph {et~al.}(2022)\citenamefont {Pan}, \citenamefont {He}, \citenamefont {Helm}, \citenamefont {Chen}, \citenamefont {Schnelle},\ and\ \citenamefont {Felser}}]{RN40}%
  \BibitemOpen
  \bibfield  {author} {\bibinfo {author} {\bibfnamefont {Y.}~\bibnamefont {Pan}}, \bibinfo {author} {\bibfnamefont {B.}~\bibnamefont {He}}, \bibinfo {author} {\bibfnamefont {T.}~\bibnamefont {Helm}}, \bibinfo {author} {\bibfnamefont {D.}~\bibnamefont {Chen}}, \bibinfo {author} {\bibfnamefont {W.}~\bibnamefont {Schnelle}},\ and\ \bibinfo {author} {\bibfnamefont {C.}~\bibnamefont {Felser}},\ }\bibfield  {title} {\bibinfo {title} {Ultrahigh transverse thermoelectric power factor in flexible {Weyl} semimetal {WTe$_2$}},\ }\href@noop {} {\bibfield  {journal} {\bibinfo  {journal} {Nat. Commun.}\ }\textbf {\bibinfo {volume} {13}},\ \bibinfo {pages} {3909} (\bibinfo {year} {2022})}\BibitemShut {NoStop}%
\bibitem [{\citenamefont {v.~Ettingshausen}\ and\ \citenamefont {Nernst}(1886)}]{RN44}%
  \BibitemOpen
  \bibfield  {author} {\bibinfo {author} {\bibfnamefont {A.}~\bibnamefont {v.~Ettingshausen}}\ and\ \bibinfo {author} {\bibfnamefont {W.}~\bibnamefont {Nernst}},\ }\bibfield  {title} {\bibinfo {title} {Ueber das auftreten electromotorischer kräfte in metallplatten, welche von einem wärmestrome durchflossen werden und sich im magnetischen felde befinden},\ }\href@noop {} {\bibfield  {journal} {\bibinfo  {journal} {Ann. Phys.}\ }\textbf {\bibinfo {volume} {265}},\ \bibinfo {pages} {343} (\bibinfo {year} {1886})}\BibitemShut {NoStop}%
\bibitem [{\citenamefont {Sakai}\ \emph {et~al.}(2018)\citenamefont {Sakai}, \citenamefont {Mizuta}, \citenamefont {Nugroho}, \citenamefont {Sihombing}, \citenamefont {Koretsune}, \citenamefont {Suzuki}, \citenamefont {Takemori}, \citenamefont {Ishii}, \citenamefont {Nishio-Hamane}, \citenamefont {Arita}, \citenamefont {Goswami},\ and\ \citenamefont {Nakatsuji}}]{RN38}%
  \BibitemOpen
  \bibfield  {author} {\bibinfo {author} {\bibfnamefont {A.}~\bibnamefont {Sakai}}, \bibinfo {author} {\bibfnamefont {Y.~P.}\ \bibnamefont {Mizuta}}, \bibinfo {author} {\bibfnamefont {A.~A.}\ \bibnamefont {Nugroho}}, \bibinfo {author} {\bibfnamefont {R.}~\bibnamefont {Sihombing}}, \bibinfo {author} {\bibfnamefont {T.}~\bibnamefont {Koretsune}}, \bibinfo {author} {\bibfnamefont {M.-T.}\ \bibnamefont {Suzuki}}, \bibinfo {author} {\bibfnamefont {N.}~\bibnamefont {Takemori}}, \bibinfo {author} {\bibfnamefont {R.}~\bibnamefont {Ishii}}, \bibinfo {author} {\bibfnamefont {D.}~\bibnamefont {Nishio-Hamane}}, \bibinfo {author} {\bibfnamefont {R.}~\bibnamefont {Arita}}, \bibinfo {author} {\bibfnamefont {P.}~\bibnamefont {Goswami}},\ and\ \bibinfo {author} {\bibfnamefont {S.}~\bibnamefont {Nakatsuji}},\ }\bibfield  {title} {\bibinfo {title} {Giant anomalous {Nernst} effect and quantum-critical scaling in a ferromagnetic semimetal},\ }\href@noop {} {\bibfield  {journal} {\bibinfo  {journal} {Nat. Phys.}\ }\textbf {\bibinfo {volume} {14}},\ \bibinfo {pages} {1119} (\bibinfo {year} {2018})}\BibitemShut {NoStop}%
\bibitem [{\citenamefont {Ikhlas}\ \emph {et~al.}(2017)\citenamefont {Ikhlas}, \citenamefont {Tomita}, \citenamefont {Koretsune}, \citenamefont {Suzuki}, \citenamefont {Nishio-Hamane}, \citenamefont {Arita}, \citenamefont {Otani},\ and\ \citenamefont {Nakatsuji}}]{RN24}%
  \BibitemOpen
  \bibfield  {author} {\bibinfo {author} {\bibfnamefont {M.}~\bibnamefont {Ikhlas}}, \bibinfo {author} {\bibfnamefont {T.}~\bibnamefont {Tomita}}, \bibinfo {author} {\bibfnamefont {T.}~\bibnamefont {Koretsune}}, \bibinfo {author} {\bibfnamefont {M.~T.}\ \bibnamefont {Suzuki}}, \bibinfo {author} {\bibfnamefont {D.}~\bibnamefont {Nishio-Hamane}}, \bibinfo {author} {\bibfnamefont {R.}~\bibnamefont {Arita}}, \bibinfo {author} {\bibfnamefont {Y.}~\bibnamefont {Otani}},\ and\ \bibinfo {author} {\bibfnamefont {S.}~\bibnamefont {Nakatsuji}},\ }\bibfield  {title} {\bibinfo {title} {Large anomalous {Nernst} effect at room temperature in a chiral antiferromagnet},\ }\href@noop {} {\bibfield  {journal} {\bibinfo  {journal} {Nat. Phys.}\ }\textbf {\bibinfo {volume} {13}},\ \bibinfo {pages} {1085} (\bibinfo {year} {2017})}\BibitemShut {NoStop}%
\bibitem [{\citenamefont {Chuang}\ \emph {et~al.}(2017)\citenamefont {Chuang}, \citenamefont {Su}, \citenamefont {Wu},\ and\ \citenamefont {Huang}}]{RN43}%
  \BibitemOpen
  \bibfield  {author} {\bibinfo {author} {\bibfnamefont {T.~C.}\ \bibnamefont {Chuang}}, \bibinfo {author} {\bibfnamefont {P.~L.}\ \bibnamefont {Su}}, \bibinfo {author} {\bibfnamefont {P.~H.}\ \bibnamefont {Wu}},\ and\ \bibinfo {author} {\bibfnamefont {S.~Y.}\ \bibnamefont {Huang}},\ }\bibfield  {title} {\bibinfo {title} {Enhancement of the anomalous {Nernst} effect in ferromagnetic thin films},\ }\href@noop {} {\bibfield  {journal} {\bibinfo  {journal} {Phys. Rev. B}\ }\textbf {\bibinfo {volume} {96}},\ \bibinfo {pages} {174406} (\bibinfo {year} {2017})}\BibitemShut {NoStop}%
\bibitem [{\citenamefont {Sakuraba}\ \emph {et~al.}(2013)\citenamefont {Sakuraba}, \citenamefont {Hasegawa}, \citenamefont {Mizuguchi}, \citenamefont {Kubota}, \citenamefont {Mizukami}, \citenamefont {Miyazaki},\ and\ \citenamefont {Takanashi}}]{ANE_thermopile_2013}%
  \BibitemOpen
  \bibfield  {author} {\bibinfo {author} {\bibfnamefont {Y.}~\bibnamefont {Sakuraba}}, \bibinfo {author} {\bibfnamefont {K.}~\bibnamefont {Hasegawa}}, \bibinfo {author} {\bibfnamefont {M.}~\bibnamefont {Mizuguchi}}, \bibinfo {author} {\bibfnamefont {T.}~\bibnamefont {Kubota}}, \bibinfo {author} {\bibfnamefont {S.}~\bibnamefont {Mizukami}}, \bibinfo {author} {\bibfnamefont {T.}~\bibnamefont {Miyazaki}},\ and\ \bibinfo {author} {\bibfnamefont {K.}~\bibnamefont {Takanashi}},\ }\bibfield  {title} {\bibinfo {title} {Anomalous {Nernst} effect in $\mathrm{L1}_0-\mathrm{FePt}/\mathrm{MnGa}$ thermopiles for new thermoelectric applications},\ }\href@noop {} {\bibfield  {journal} {\bibinfo  {journal} {Appl. Phys. Express}\ }\textbf {\bibinfo {volume} {6}},\ \bibinfo {pages} {033003} (\bibinfo {year} {2013})}\BibitemShut {NoStop}%
\bibitem [{\citenamefont {Noguchi}\ \emph {et~al.}(2024)\citenamefont {Noguchi}, \citenamefont {Fujiwara}, \citenamefont {Yanagi}, \citenamefont {Suzuki}, \citenamefont {Hirai}, \citenamefont {Seki}, \citenamefont {Uchida},\ and\ \citenamefont {Tsukazaki}}]{noguchi2024bipolarity}%
  \BibitemOpen
  \bibfield  {author} {\bibinfo {author} {\bibfnamefont {S.}~\bibnamefont {Noguchi}}, \bibinfo {author} {\bibfnamefont {K.}~\bibnamefont {Fujiwara}}, \bibinfo {author} {\bibfnamefont {Y.}~\bibnamefont {Yanagi}}, \bibinfo {author} {\bibfnamefont {M.-T.}\ \bibnamefont {Suzuki}}, \bibinfo {author} {\bibfnamefont {T.}~\bibnamefont {Hirai}}, \bibinfo {author} {\bibfnamefont {T.}~\bibnamefont {Seki}}, \bibinfo {author} {\bibfnamefont {K.-i.}\ \bibnamefont {Uchida}},\ and\ \bibinfo {author} {\bibfnamefont {A.}~\bibnamefont {Tsukazaki}},\ }\bibfield  {title} {\bibinfo {title} {Bipolarity of large anomalous {Nernst} effect in {Weyl} magnet-based alloy films},\ }\href@noop {} {\bibfield  {journal} {\bibinfo  {journal} {Nature Phys.}\ }\textbf {\bibinfo {volume} {20}},\ \bibinfo {pages} {254} (\bibinfo {year} {2024})}\BibitemShut {NoStop}%
\bibitem [{\citenamefont {Modak}\ \emph {et~al.}(2022)\citenamefont {Modak}, \citenamefont {Sakuraba}, \citenamefont {Hirai}, \citenamefont {Yagi}, \citenamefont {Sepehri-Amin}, \citenamefont {Zhou}, \citenamefont {Masuda}, \citenamefont {Seki}, \citenamefont {Takanashi}, \citenamefont {Ohkubo} \emph {et~al.}}]{modak2022sm}%
  \BibitemOpen
  \bibfield  {author} {\bibinfo {author} {\bibfnamefont {R.}~\bibnamefont {Modak}}, \bibinfo {author} {\bibfnamefont {Y.}~\bibnamefont {Sakuraba}}, \bibinfo {author} {\bibfnamefont {T.}~\bibnamefont {Hirai}}, \bibinfo {author} {\bibfnamefont {T.}~\bibnamefont {Yagi}}, \bibinfo {author} {\bibfnamefont {H.}~\bibnamefont {Sepehri-Amin}}, \bibinfo {author} {\bibfnamefont {W.}~\bibnamefont {Zhou}}, \bibinfo {author} {\bibfnamefont {H.}~\bibnamefont {Masuda}}, \bibinfo {author} {\bibfnamefont {T.}~\bibnamefont {Seki}}, \bibinfo {author} {\bibfnamefont {K.}~\bibnamefont {Takanashi}}, \bibinfo {author} {\bibfnamefont {T.}~\bibnamefont {Ohkubo}}, \emph {et~al.},\ }\bibfield  {title} {\bibinfo {title} {{Sm}-{Co}-based amorphous alloy films for zero-field operation of transverse thermoelectric generation},\ }\href@noop {} {\bibfield  {journal} {\bibinfo  {journal} {Sci. Technol. Adv. Mater.}\ }\textbf {\bibinfo {volume} {23}},\ \bibinfo {pages} {767} (\bibinfo {year} {2022})}\BibitemShut {NoStop}%
\bibitem [{\citenamefont {Casimir}(1945)}]{RN18}%
  \BibitemOpen
  \bibfield  {author} {\bibinfo {author} {\bibfnamefont {H.~B.~G.}\ \bibnamefont {Casimir}},\ }\bibfield  {title} {\bibinfo {title} {On {Onsager} principle of microscopic reversibility},\ }\href@noop {} {\bibfield  {journal} {\bibinfo  {journal} {Rev. Mod. Phys.}\ }\textbf {\bibinfo {volume} {17}},\ \bibinfo {pages} {343} (\bibinfo {year} {1945})}\BibitemShut {NoStop}%
\bibitem [{\citenamefont {Onsager}(1931)}]{RN19}%
  \BibitemOpen
  \bibfield  {author} {\bibinfo {author} {\bibfnamefont {L.}~\bibnamefont {Onsager}},\ }\bibfield  {title} {\bibinfo {title} {Reciprocal relations in irreversible processes. i},\ }\href@noop {} {\bibfield  {journal} {\bibinfo  {journal} {Phys. Rev.}\ }\textbf {\bibinfo {volume} {37}},\ \bibinfo {pages} {405} (\bibinfo {year} {1931})}\BibitemShut {NoStop}%
\bibitem [{\citenamefont {Grimmer}(1993)}]{RN17}%
  \BibitemOpen
  \bibfield  {author} {\bibinfo {author} {\bibfnamefont {H.}~\bibnamefont {Grimmer}},\ }\bibfield  {title} {\bibinfo {title} {General relations for transport properties in magnetically ordered crystals},\ }\href@noop {} {\bibfield  {journal} {\bibinfo  {journal} {Acta Crystallogr. Sect. A}\ }\textbf {\bibinfo {volume} {49}},\ \bibinfo {pages} {763} (\bibinfo {year} {1993})}\BibitemShut {NoStop}%
\bibitem [{\citenamefont {Kurumaji}(2023)}]{RN9}%
  \BibitemOpen
  \bibfield  {author} {\bibinfo {author} {\bibfnamefont {T.}~\bibnamefont {Kurumaji}},\ }\bibfield  {title} {\bibinfo {title} {Symmetry-based requirement for the measurement of electrical and thermal {Hall} conductivity under an in-plane magnetic field},\ }\href@noop {} {\bibfield  {journal} {\bibinfo  {journal} {Phys. Rev. Res.}\ }\textbf {\bibinfo {volume} {5}} (\bibinfo {year} {2023})}\BibitemShut {NoStop}%
\bibitem [{\citenamefont {Nishihaya}\ \emph {et~al.}(2025{\natexlab{a}})\citenamefont {Nishihaya}, \citenamefont {Ishizuka}, \citenamefont {Deguchi}, \citenamefont {Nakamura}, \citenamefont {Yoneda}, \citenamefont {Lee}, \citenamefont {Kriener},\ and\ \citenamefont {Uchida}}]{RN4}%
  \BibitemOpen
  \bibfield  {author} {\bibinfo {author} {\bibfnamefont {S.}~\bibnamefont {Nishihaya}}, \bibinfo {author} {\bibfnamefont {H.}~\bibnamefont {Ishizuka}}, \bibinfo {author} {\bibfnamefont {Y.}~\bibnamefont {Deguchi}}, \bibinfo {author} {\bibfnamefont {A.}~\bibnamefont {Nakamura}}, \bibinfo {author} {\bibfnamefont {T.}~\bibnamefont {Yoneda}}, \bibinfo {author} {\bibfnamefont {H.}~\bibnamefont {Lee}}, \bibinfo {author} {\bibfnamefont {M.}~\bibnamefont {Kriener}},\ and\ \bibinfo {author} {\bibfnamefont {M.}~\bibnamefont {Uchida}},\ }\bibfield  {title} {\bibinfo {title} {Anomalous {Hall} effect in the {Dirac} semimetal {Cd$_3$As$_2$} probed by in-plane magnetic field},\ }\href@noop {} {\bibfield  {journal} {\bibinfo  {journal} {Phys. Rev. Lett.}\ }\textbf {\bibinfo {volume} {135}} (\bibinfo {year} {2025}{\natexlab{a}})}\BibitemShut {NoStop}%
\bibitem [{\citenamefont {Chen}\ \emph {et~al.}(2025)\citenamefont {Chen}, \citenamefont {Cui}, \citenamefont {Wu}, \citenamefont {Wu}, \citenamefont {Pei}, \citenamefont {Wang}, \citenamefont {Chen}, \citenamefont {Xu}, \citenamefont {Che}, \citenamefont {Yuan}, \citenamefont {Xiao},\ and\ \citenamefont {Wu}}]{RN5}%
  \BibitemOpen
  \bibfield  {author} {\bibinfo {author} {\bibfnamefont {H.}~\bibnamefont {Chen}}, \bibinfo {author} {\bibfnamefont {Y.}~\bibnamefont {Cui}}, \bibinfo {author} {\bibfnamefont {T.}~\bibnamefont {Wu}}, \bibinfo {author} {\bibfnamefont {Y.}~\bibnamefont {Wu}}, \bibinfo {author} {\bibfnamefont {K.}~\bibnamefont {Pei}}, \bibinfo {author} {\bibfnamefont {Y.}~\bibnamefont {Wang}}, \bibinfo {author} {\bibfnamefont {Y.}~\bibnamefont {Chen}}, \bibinfo {author} {\bibfnamefont {H.}~\bibnamefont {Xu}}, \bibinfo {author} {\bibfnamefont {R.}~\bibnamefont {Che}}, \bibinfo {author} {\bibfnamefont {Z.}~\bibnamefont {Yuan}}, \bibinfo {author} {\bibfnamefont {C.}~\bibnamefont {Xiao}},\ and\ \bibinfo {author} {\bibfnamefont {Y.}~\bibnamefont {Wu}},\ }\bibfield  {title} {\bibinfo {title} {Strain-induced in-plane anomalous {Hall} effect in single-crystalline {Fe}(211) films},\ }\href@noop {} {\bibfield  {journal} {\bibinfo  {journal} {Phys. Rev. B}\ }\textbf {\bibinfo {volume} {111}} (\bibinfo {year} {2025})}\BibitemShut {NoStop}%
\bibitem [{\citenamefont {Liang}\ \emph {et~al.}(2018)\citenamefont {Liang}, \citenamefont {Lin}, \citenamefont {Gibson}, \citenamefont {Kushwaha}, \citenamefont {Liu}, \citenamefont {Wang}, \citenamefont {Xiong}, \citenamefont {Sobota}, \citenamefont {Hashimoto}, \citenamefont {Kirchmann}, \citenamefont {Shen}, \citenamefont {Cava},\ and\ \citenamefont {Ong}}]{RN14}%
  \BibitemOpen
  \bibfield  {author} {\bibinfo {author} {\bibfnamefont {T.}~\bibnamefont {Liang}}, \bibinfo {author} {\bibfnamefont {J.}~\bibnamefont {Lin}}, \bibinfo {author} {\bibfnamefont {Q.}~\bibnamefont {Gibson}}, \bibinfo {author} {\bibfnamefont {S.}~\bibnamefont {Kushwaha}}, \bibinfo {author} {\bibfnamefont {M.}~\bibnamefont {Liu}}, \bibinfo {author} {\bibfnamefont {W.}~\bibnamefont {Wang}}, \bibinfo {author} {\bibfnamefont {H.}~\bibnamefont {Xiong}}, \bibinfo {author} {\bibfnamefont {J.~A.}\ \bibnamefont {Sobota}}, \bibinfo {author} {\bibfnamefont {M.}~\bibnamefont {Hashimoto}}, \bibinfo {author} {\bibfnamefont {P.~S.}\ \bibnamefont {Kirchmann}}, \bibinfo {author} {\bibfnamefont {Z.-X.}\ \bibnamefont {Shen}}, \bibinfo {author} {\bibfnamefont {R.~J.}\ \bibnamefont {Cava}},\ and\ \bibinfo {author} {\bibfnamefont {N.~P.}\ \bibnamefont {Ong}},\ }\bibfield  {title} {\bibinfo {title} {Anomalous {Hall} effect in {ZrTe$_5$}},\ }\href@noop {} {\bibfield  {journal} {\bibinfo  {journal} {Nat. Phys.}\ }\textbf {\bibinfo {volume} {14}},\ \bibinfo {pages} {451} (\bibinfo {year} {2018})}\BibitemShut {NoStop}%
\bibitem [{\citenamefont {Zhou}\ \emph {et~al.}(2022)\citenamefont {Zhou}, \citenamefont {Zhang}, \citenamefont {Lin}, \citenamefont {Cao}, \citenamefont {Zhou}, \citenamefont {Jiang}, \citenamefont {Du}, \citenamefont {Tang}, \citenamefont {Shi}, \citenamefont {Jiang}, \citenamefont {Cao}, \citenamefont {Lin}, \citenamefont {Fu}, \citenamefont {Zhu}, \citenamefont {Guo}, \citenamefont {Huang}, \citenamefont {Yao}, \citenamefont {Parkin}, \citenamefont {Zhou}, \citenamefont {Gao}, \citenamefont {Wang}, \citenamefont {Hou}, \citenamefont {Yao}, \citenamefont {Suenaga}, \citenamefont {Wu},\ and\ \citenamefont {Liu}}]{RN22}%
  \BibitemOpen
  \bibfield  {author} {\bibinfo {author} {\bibfnamefont {J.}~\bibnamefont {Zhou}}, \bibinfo {author} {\bibfnamefont {W.}~\bibnamefont {Zhang}}, \bibinfo {author} {\bibfnamefont {Y.~C.}\ \bibnamefont {Lin}}, \bibinfo {author} {\bibfnamefont {J.}~\bibnamefont {Cao}}, \bibinfo {author} {\bibfnamefont {Y.}~\bibnamefont {Zhou}}, \bibinfo {author} {\bibfnamefont {W.}~\bibnamefont {Jiang}}, \bibinfo {author} {\bibfnamefont {H.}~\bibnamefont {Du}}, \bibinfo {author} {\bibfnamefont {B.}~\bibnamefont {Tang}}, \bibinfo {author} {\bibfnamefont {J.}~\bibnamefont {Shi}}, \bibinfo {author} {\bibfnamefont {B.}~\bibnamefont {Jiang}}, \bibinfo {author} {\bibfnamefont {X.}~\bibnamefont {Cao}}, \bibinfo {author} {\bibfnamefont {B.}~\bibnamefont {Lin}}, \bibinfo {author} {\bibfnamefont {Q.}~\bibnamefont {Fu}}, \bibinfo {author} {\bibfnamefont {C.}~\bibnamefont {Zhu}}, \bibinfo {author} {\bibfnamefont {W.}~\bibnamefont {Guo}}, \bibinfo {author} {\bibfnamefont {Y.}~\bibnamefont {Huang}}, \bibinfo {author} {\bibfnamefont {Y.}~\bibnamefont {Yao}}, \bibinfo {author} {\bibfnamefont {S.~S.~P.}\ \bibnamefont {Parkin}}, \bibinfo {author} {\bibfnamefont {J.}~\bibnamefont {Zhou}}, \bibinfo {author} {\bibfnamefont {Y.}~\bibnamefont {Gao}}, \bibinfo {author} {\bibfnamefont {Y.}~\bibnamefont {Wang}}, \bibinfo {author} {\bibfnamefont {Y.}~\bibnamefont {Hou}}, \bibinfo {author} {\bibfnamefont {Y.}~\bibnamefont {Yao}}, \bibinfo {author} {\bibfnamefont {K.}~\bibnamefont {Suenaga}}, \bibinfo {author} {\bibfnamefont {X.}~\bibnamefont {Wu}},\ and\ \bibinfo {author} {\bibfnamefont {Z.}~\bibnamefont {Liu}},\ }\bibfield  {title} {\bibinfo {title} {Heterodimensional superlattice with in-plane anomalous {Hall} effect},\ }\href@noop {} {\bibfield  {journal} {\bibinfo  {journal} {Nature}\ }\textbf {\bibinfo {volume} {609}},\ \bibinfo {pages} {46} (\bibinfo {year} {2022})}\BibitemShut {NoStop}%
\bibitem [{\citenamefont {Peng}\ \emph {et~al.}(2024)\citenamefont {Peng}, \citenamefont {Liu}, \citenamefont {Pan}, \citenamefont {Wang}, \citenamefont {Chen}, \citenamefont {Zhang}, \citenamefont {Yu}, \citenamefont {Shen}, \citenamefont {Yang}, \citenamefont {Niu}, \citenamefont {Gao},\ and\ \citenamefont {Hou}}]{RN7}%
  \BibitemOpen
  \bibfield  {author} {\bibinfo {author} {\bibfnamefont {W.}~\bibnamefont {Peng}}, \bibinfo {author} {\bibfnamefont {Z.}~\bibnamefont {Liu}}, \bibinfo {author} {\bibfnamefont {H.}~\bibnamefont {Pan}}, \bibinfo {author} {\bibfnamefont {P.}~\bibnamefont {Wang}}, \bibinfo {author} {\bibfnamefont {Y.}~\bibnamefont {Chen}}, \bibinfo {author} {\bibfnamefont {J.}~\bibnamefont {Zhang}}, \bibinfo {author} {\bibfnamefont {X.}~\bibnamefont {Yu}}, \bibinfo {author} {\bibfnamefont {J.}~\bibnamefont {Shen}}, \bibinfo {author} {\bibfnamefont {M.}~\bibnamefont {Yang}}, \bibinfo {author} {\bibfnamefont {Q.}~\bibnamefont {Niu}}, \bibinfo {author} {\bibfnamefont {Y.}~\bibnamefont {Gao}},\ and\ \bibinfo {author} {\bibfnamefont {D.}~\bibnamefont {Hou}},\ }\bibfield  {title} {\bibinfo {title} {Observation of the in-plane anomalous {Hall} effect induced by octupole in magnetization space},\ }\href@noop {} {\bibfield  {journal} {\bibinfo  {journal} {\texttt{arXiv}}\ } (\bibinfo {year} {2024})}\BibitemShut {NoStop}%
\bibitem [{\citenamefont {Nishihaya}\ \emph {et~al.}(2025{\natexlab{b}})\citenamefont {Nishihaya}, \citenamefont {Matsuki}, \citenamefont {Kaminakamura}, \citenamefont {Sugeno}, \citenamefont {Jiang}, \citenamefont {Murakami}, \citenamefont {Arita}, \citenamefont {Ishizuka},\ and\ \citenamefont {Uchida}}]{RN3}%
  \BibitemOpen
  \bibfield  {author} {\bibinfo {author} {\bibfnamefont {S.}~\bibnamefont {Nishihaya}}, \bibinfo {author} {\bibfnamefont {Y.}~\bibnamefont {Matsuki}}, \bibinfo {author} {\bibfnamefont {H.}~\bibnamefont {Kaminakamura}}, \bibinfo {author} {\bibfnamefont {H.}~\bibnamefont {Sugeno}}, \bibinfo {author} {\bibfnamefont {M.-C.}\ \bibnamefont {Jiang}}, \bibinfo {author} {\bibfnamefont {Y.}~\bibnamefont {Murakami}}, \bibinfo {author} {\bibfnamefont {R.}~\bibnamefont {Arita}}, \bibinfo {author} {\bibfnamefont {H.}~\bibnamefont {Ishizuka}},\ and\ \bibinfo {author} {\bibfnamefont {M.}~\bibnamefont {Uchida}},\ }\bibfield  {title} {\bibinfo {title} {Spontaneous in-plane anomalous {Hall} response observed in a ferromagnetic oxide},\ }\href@noop {} {\bibfield  {journal} {\bibinfo  {journal} {Adv. Mater.}\ } (\bibinfo {year} {2025}{\natexlab{b}})}\BibitemShut {NoStop}%
\bibitem [{\citenamefont {Nagaosa}\ \emph {et~al.}(2010)\citenamefont {Nagaosa}, \citenamefont {Sinova}, \citenamefont {Onoda}, \citenamefont {MacDonald},\ and\ \citenamefont {Ong}}]{RN32}%
  \BibitemOpen
  \bibfield  {author} {\bibinfo {author} {\bibfnamefont {N.}~\bibnamefont {Nagaosa}}, \bibinfo {author} {\bibfnamefont {J.}~\bibnamefont {Sinova}}, \bibinfo {author} {\bibfnamefont {S.}~\bibnamefont {Onoda}}, \bibinfo {author} {\bibfnamefont {A.~H.}\ \bibnamefont {MacDonald}},\ and\ \bibinfo {author} {\bibfnamefont {N.~P.}\ \bibnamefont {Ong}},\ }\bibfield  {title} {\bibinfo {title} {Anomalous {Hall} effect},\ }\href@noop {} {\bibfield  {journal} {\bibinfo  {journal} {Rev. Mod. Phys.}\ }\textbf {\bibinfo {volume} {82}},\ \bibinfo {pages} {1539} (\bibinfo {year} {2010})}\BibitemShut {NoStop}%
\bibitem [{\citenamefont {Guin}\ \emph {et~al.}(2019)\citenamefont {Guin}, \citenamefont {Manna}, \citenamefont {Noky}, \citenamefont {Watzman}, \citenamefont {Fu}, \citenamefont {Kumar}, \citenamefont {Schnelle}, \citenamefont {Shekhar}, \citenamefont {Sun}, \citenamefont {Gooth},\ and\ \citenamefont {Felser}}]{RN39}%
  \BibitemOpen
  \bibfield  {author} {\bibinfo {author} {\bibfnamefont {S.~N.}\ \bibnamefont {Guin}}, \bibinfo {author} {\bibfnamefont {K.}~\bibnamefont {Manna}}, \bibinfo {author} {\bibfnamefont {J.}~\bibnamefont {Noky}}, \bibinfo {author} {\bibfnamefont {S.~J.}\ \bibnamefont {Watzman}}, \bibinfo {author} {\bibfnamefont {C.}~\bibnamefont {Fu}}, \bibinfo {author} {\bibfnamefont {N.}~\bibnamefont {Kumar}}, \bibinfo {author} {\bibfnamefont {W.}~\bibnamefont {Schnelle}}, \bibinfo {author} {\bibfnamefont {C.}~\bibnamefont {Shekhar}}, \bibinfo {author} {\bibfnamefont {Y.}~\bibnamefont {Sun}}, \bibinfo {author} {\bibfnamefont {J.}~\bibnamefont {Gooth}},\ and\ \bibinfo {author} {\bibfnamefont {C.}~\bibnamefont {Felser}},\ }\bibfield  {title} {\bibinfo {title} {Anomalous {Nernst} effect beyond the magnetization scaling relation in the ferromagnetic {Heusler} compound {Co$_2$MnGa}},\ }\href@noop {} {\bibfield  {journal} {\bibinfo  {journal} {NPG Asia Mater.}\ }\textbf {\bibinfo {volume} {11}},\ \bibinfo {pages} {16} (\bibinfo {year} {2019})}\BibitemShut {NoStop}%
\bibitem [{\citenamefont {Chen}\ \emph {et~al.}(2022)\citenamefont {Chen}, \citenamefont {Minami}, \citenamefont {Sakai}, \citenamefont {Wang}, \citenamefont {Feng}, \citenamefont {Nomoto}, \citenamefont {Hirayama}, \citenamefont {Ishii}, \citenamefont {Koretsune}, \citenamefont {Arita},\ and\ \citenamefont {Nakatsuji}}]{science_iron_base}%
  \BibitemOpen
  \bibfield  {author} {\bibinfo {author} {\bibfnamefont {T.}~\bibnamefont {Chen}}, \bibinfo {author} {\bibfnamefont {S.}~\bibnamefont {Minami}}, \bibinfo {author} {\bibfnamefont {A.}~\bibnamefont {Sakai}}, \bibinfo {author} {\bibfnamefont {Y.}~\bibnamefont {Wang}}, \bibinfo {author} {\bibfnamefont {Z.}~\bibnamefont {Feng}}, \bibinfo {author} {\bibfnamefont {T.}~\bibnamefont {Nomoto}}, \bibinfo {author} {\bibfnamefont {M.}~\bibnamefont {Hirayama}}, \bibinfo {author} {\bibfnamefont {R.}~\bibnamefont {Ishii}}, \bibinfo {author} {\bibfnamefont {T.}~\bibnamefont {Koretsune}}, \bibinfo {author} {\bibfnamefont {R.}~\bibnamefont {Arita}},\ and\ \bibinfo {author} {\bibfnamefont {S.}~\bibnamefont {Nakatsuji}},\ }\bibfield  {title} {\bibinfo {title} {Large anomalous {Nernst} effect and nodal plane in an iron-based kagome ferromagnet},\ }\href@noop {} {\bibfield  {journal} {\bibinfo  {journal} {Science Advances}\ }\textbf {\bibinfo {volume} {8}},\ \bibinfo {pages} {eabk1480} (\bibinfo {year} {2022})}\BibitemShut {NoStop}%
\bibitem [{\citenamefont {Wei}\ \emph {et~al.}(2009)\citenamefont {Wei}, \citenamefont {Bao}, \citenamefont {Pu}, \citenamefont {Lau},\ and\ \citenamefont {Shi}}]{graphene_ane}%
  \BibitemOpen
  \bibfield  {author} {\bibinfo {author} {\bibfnamefont {P.}~\bibnamefont {Wei}}, \bibinfo {author} {\bibfnamefont {W.}~\bibnamefont {Bao}}, \bibinfo {author} {\bibfnamefont {Y.}~\bibnamefont {Pu}}, \bibinfo {author} {\bibfnamefont {C.~N.}\ \bibnamefont {Lau}},\ and\ \bibinfo {author} {\bibfnamefont {J.}~\bibnamefont {Shi}},\ }\bibfield  {title} {\bibinfo {title} {Anomalous thermoelectric transport of {Dirac} particles in graphene},\ }\href@noop {} {\bibfield  {journal} {\bibinfo  {journal} {Phys. Rev. Lett.}\ }\textbf {\bibinfo {volume} {102}},\ \bibinfo {pages} {166808} (\bibinfo {year} {2009})}\BibitemShut {NoStop}%
\bibitem [{\citenamefont {Ghosh}\ \emph {et~al.}(2019)\citenamefont {Ghosh}, \citenamefont {Das},\ and\ \citenamefont {Mahendiran}}]{Ghosh2019}%
  \BibitemOpen
  \bibfield  {author} {\bibinfo {author} {\bibfnamefont {A.}~\bibnamefont {Ghosh}}, \bibinfo {author} {\bibfnamefont {R.}~\bibnamefont {Das}},\ and\ \bibinfo {author} {\bibfnamefont {R.}~\bibnamefont {Mahendiran}},\ }\bibfield  {title} {\bibinfo {title} {Skew scattering dominated anomalous nernst effect in la$_{1-x}$na$_x$mno$_3$},\ }\href {https://doi.org/10.1063/1.5081063} {\bibfield  {journal} {\bibinfo  {journal} {Journal of Applied Physics}\ }\textbf {\bibinfo {volume} {125}},\ \bibinfo {pages} {153902} (\bibinfo {year} {2019})}\BibitemShut {NoStop}%
\bibitem [{\citenamefont {Chanda}\ \emph {et~al.}(2022)\citenamefont {Chanda}, \citenamefont {Rani}, \citenamefont {Nag}, \citenamefont {Alam}, \citenamefont {Suresh}, \citenamefont {Phan},\ and\ \citenamefont {Srikanth}}]{Chanda2022}%
  \BibitemOpen
  \bibfield  {author} {\bibinfo {author} {\bibfnamefont {A.}~\bibnamefont {Chanda}}, \bibinfo {author} {\bibfnamefont {D.}~\bibnamefont {Rani}}, \bibinfo {author} {\bibfnamefont {J.}~\bibnamefont {Nag}}, \bibinfo {author} {\bibfnamefont {A.}~\bibnamefont {Alam}}, \bibinfo {author} {\bibfnamefont {K.~G.}\ \bibnamefont {Suresh}}, \bibinfo {author} {\bibfnamefont {M.~H.}\ \bibnamefont {Phan}},\ and\ \bibinfo {author} {\bibfnamefont {H.}~\bibnamefont {Srikanth}},\ }\bibfield  {title} {\bibinfo {title} {Emergence of asymmetric skew-scattering dominated anomalous nernst effect in the spin gapless semiconductors co$_{1+x}$fe$_{1-x}$crga},\ }\href {https://doi.org/10.1103/PhysRevB.106.134416} {\bibfield  {journal} {\bibinfo  {journal} {Physical Review B}\ }\textbf {\bibinfo {volume} {106}},\ \bibinfo {pages} {134416} (\bibinfo {year} {2022})}\BibitemShut {NoStop}%
\bibitem [{\citenamefont {Ray}\ \emph {et~al.}(2026)\citenamefont {Ray}, \citenamefont {Biswas}, \citenamefont {Modak}, \citenamefont {Gupta}, \citenamefont {Toyama}, \citenamefont {Alagarsamy}, \citenamefont {Hirai}, \citenamefont {i.~Uchida},\ and\ \citenamefont {Sakuraba}}]{Ray2026}%
  \BibitemOpen
  \bibfield  {author} {\bibinfo {author} {\bibfnamefont {A.}~\bibnamefont {Ray}}, \bibinfo {author} {\bibfnamefont {S.}~\bibnamefont {Biswas}}, \bibinfo {author} {\bibfnamefont {R.}~\bibnamefont {Modak}}, \bibinfo {author} {\bibfnamefont {N.~K.}\ \bibnamefont {Gupta}}, \bibinfo {author} {\bibfnamefont {R.}~\bibnamefont {Toyama}}, \bibinfo {author} {\bibfnamefont {P.}~\bibnamefont {Alagarsamy}}, \bibinfo {author} {\bibfnamefont {T.}~\bibnamefont {Hirai}}, \bibinfo {author} {\bibfnamefont {K.}~\bibnamefont {i.~Uchida}},\ and\ \bibinfo {author} {\bibfnamefont {Y.}~\bibnamefont {Sakuraba}},\ }\bibfield  {title} {\bibinfo {title} {Influence of extrinsic skew scattering on the enhancement of the anomalous nernst coefficient in cofe thin films by cu--ir addition},\ }\href {https://doi.org/10.1103/s264-n6q6} {\bibfield  {journal} {\bibinfo  {journal} {Physical Review B}\ }\textbf {\bibinfo {volume} {113}},\ \bibinfo {pages} {184444} (\bibinfo {year} {2026})}\BibitemShut {NoStop}%
\bibitem [{\citenamefont {Wang}\ \emph {et~al.}(2026)\citenamefont {Wang}, \citenamefont {Liu}, \citenamefont {Xiong}, \citenamefont {Chen},\ and\ \citenamefont {Liu}}]{Wang2026SOM}%
  \BibitemOpen
  \bibfield  {author} {\bibinfo {author} {\bibfnamefont {R.}~\bibnamefont {Wang}}, \bibinfo {author} {\bibfnamefont {Y.}~\bibnamefont {Liu}}, \bibinfo {author} {\bibfnamefont {R.}~\bibnamefont {Xiong}}, \bibinfo {author} {\bibfnamefont {X.}~\bibnamefont {Chen}},\ and\ \bibinfo {author} {\bibfnamefont {Q.}~\bibnamefont {Liu}},\ }\bibfield  {title} {\bibinfo {title} {Spin-orbit magnetism in altermagnets},\ }\href@noop {} {\bibfield  {journal} {\bibinfo  {journal} {arXiv preprint arXiv:2607.06730}\ } (\bibinfo {year} {2026})}\BibitemShut {NoStop}%
\bibitem [{\citenamefont {Wang}\ \emph {et~al.}(2025)\citenamefont {Wang}, \citenamefont {Zhang}, \citenamefont {Tian}, \citenamefont {Yu},\ and\ \citenamefont {Kagawa}}]{RN20}%
  \BibitemOpen
  \bibfield  {author} {\bibinfo {author} {\bibfnamefont {M.}~\bibnamefont {Wang}}, \bibinfo {author} {\bibfnamefont {J.~B.}\ \bibnamefont {Zhang}}, \bibinfo {author} {\bibfnamefont {D.}~\bibnamefont {Tian}}, \bibinfo {author} {\bibfnamefont {P.}~\bibnamefont {Yu}},\ and\ \bibinfo {author} {\bibfnamefont {F.}~\bibnamefont {Kagawa}},\ }\bibfield  {title} {\bibinfo {title} {Unveiling an in-plane {Hall} effect in rutile {RuO$_2$} films},\ }\href@noop {} {\bibfield  {journal} {\bibinfo  {journal} {Commun. Phys.}\ }\textbf {\bibinfo {volume} {8}} (\bibinfo {year} {2025})}\BibitemShut {NoStop}%
\bibitem [{\citenamefont {Chen}\ \emph {et~al.}(2013)\citenamefont {Chen}, \citenamefont {Chen}, \citenamefont {Tan}, \citenamefont {Xu}, \citenamefont {Xuan}, \citenamefont {Guo}, \citenamefont {Jin},\ and\ \citenamefont {Wu}}]{RN27}%
  \BibitemOpen
  \bibfield  {author} {\bibinfo {author} {\bibfnamefont {P.~F.}\ \bibnamefont {Chen}}, \bibinfo {author} {\bibfnamefont {B.~B.}\ \bibnamefont {Chen}}, \bibinfo {author} {\bibfnamefont {X.~L.}\ \bibnamefont {Tan}}, \bibinfo {author} {\bibfnamefont {H.~R.}\ \bibnamefont {Xu}}, \bibinfo {author} {\bibfnamefont {X.~F.}\ \bibnamefont {Xuan}}, \bibinfo {author} {\bibfnamefont {Z.}~\bibnamefont {Guo}}, \bibinfo {author} {\bibfnamefont {F.}~\bibnamefont {Jin}},\ and\ \bibinfo {author} {\bibfnamefont {W.~B.}\ \bibnamefont {Wu}},\ }\bibfield  {title} {\bibinfo {title} {High-{$T_C$} ferromagnetic order in {CaRuO$_3$}/{La$_{2/3}$Ca$_{1/3}$MnO$_3$} superlattices},\ }\href@noop {} {\bibfield  {journal} {\bibinfo  {journal} {Appl. Phys. Lett.}\ }\textbf {\bibinfo {volume} {103}} (\bibinfo {year} {2013})}\BibitemShut {NoStop}%
\bibitem [{\citenamefont {Liu}\ \emph {et~al.}()\citenamefont {Liu}, \citenamefont {Ding}, \citenamefont {Xu}, \citenamefont {Li}, \citenamefont {Behnia},\ and\ \citenamefont {Zhu}}]{zzw_Co3Sn2S2}%
  \BibitemOpen
  \bibfield  {author} {\bibinfo {author} {\bibfnamefont {J.}~\bibnamefont {Liu}}, \bibinfo {author} {\bibfnamefont {L.}~\bibnamefont {Ding}}, \bibinfo {author} {\bibfnamefont {L.}~\bibnamefont {Xu}}, \bibinfo {author} {\bibfnamefont {X.}~\bibnamefont {Li}}, \bibinfo {author} {\bibfnamefont {K.}~\bibnamefont {Behnia}},\ and\ \bibinfo {author} {\bibfnamefont {Z.}~\bibnamefont {Zhu}},\ }\bibfield  {title} {\bibinfo {title} {Tuning the anomalous {Nernst} and {Hall} effects with shifting the chemical potential in {Fe}-doped and {Ni}-doped {Co$_3$Sn$_2$S$_2$}},\ }\href@noop {} {\bibfield  {journal} {\bibinfo  {journal} {Journal of Physics: Condensed Matter}\ }\textbf {\bibinfo {volume} {35}},\ \bibinfo {pages} {375501}}\BibitemShut {NoStop}%
\bibitem [{\citenamefont {Li}\ \emph {et~al.}()\citenamefont {Li}, \citenamefont {Xu}, \citenamefont {Ding}, \citenamefont {Wang}, \citenamefont {Shen}, \citenamefont {Lu}, \citenamefont {Zhu},\ and\ \citenamefont {Behnia}}]{zzw_Mn3Sn}%
  \BibitemOpen
  \bibfield  {author} {\bibinfo {author} {\bibfnamefont {X.}~\bibnamefont {Li}}, \bibinfo {author} {\bibfnamefont {L.}~\bibnamefont {Xu}}, \bibinfo {author} {\bibfnamefont {L.}~\bibnamefont {Ding}}, \bibinfo {author} {\bibfnamefont {J.}~\bibnamefont {Wang}}, \bibinfo {author} {\bibfnamefont {M.}~\bibnamefont {Shen}}, \bibinfo {author} {\bibfnamefont {X.}~\bibnamefont {Lu}}, \bibinfo {author} {\bibfnamefont {Z.}~\bibnamefont {Zhu}},\ and\ \bibinfo {author} {\bibfnamefont {K.}~\bibnamefont {Behnia}},\ }\bibfield  {title} {\bibinfo {title} {Anomalous {Nernst} and {Righi-Leduc} effects in $\mathrm{Mn}_{3}\mathrm{Sn}$: {Berry} curvature and entropy flow},\ }\href@noop {} {\bibfield  {journal} {\bibinfo  {journal} {Phys. Rev. Lett.}\ }\textbf {\bibinfo {volume} {119}},\ \bibinfo {pages} {056601}}\BibitemShut {NoStop}%
\bibitem [{\citenamefont {Avery}\ \emph {et~al.}(2012)\citenamefont {Avery}, \citenamefont {Pufall},\ and\ \citenamefont {Zink}}]{permalloy}%
  \BibitemOpen
  \bibfield  {author} {\bibinfo {author} {\bibfnamefont {A.~D.}\ \bibnamefont {Avery}}, \bibinfo {author} {\bibfnamefont {M.~R.}\ \bibnamefont {Pufall}},\ and\ \bibinfo {author} {\bibfnamefont {B.~L.}\ \bibnamefont {Zink}},\ }\bibfield  {title} {\bibinfo {title} {Observation of the planar {Nernst} effect in permalloy and nickel thin films with in-plane thermal gradients},\ }\href@noop {} {\bibfield  {journal} {\bibinfo  {journal} {Phys. Rev. Lett.}\ }\textbf {\bibinfo {volume} {109}},\ \bibinfo {pages} {196602} (\bibinfo {year} {2012})}\BibitemShut {NoStop}%
\bibitem [{\citenamefont {Pu}\ \emph {et~al.}(2006)\citenamefont {Pu}, \citenamefont {Johnston-Halperin}, \citenamefont {Awschalom},\ and\ \citenamefont {Shi}}]{planar_Nernst}%
  \BibitemOpen
  \bibfield  {author} {\bibinfo {author} {\bibfnamefont {Y.}~\bibnamefont {Pu}}, \bibinfo {author} {\bibfnamefont {E.}~\bibnamefont {Johnston-Halperin}}, \bibinfo {author} {\bibfnamefont {D.~D.}\ \bibnamefont {Awschalom}},\ and\ \bibinfo {author} {\bibfnamefont {J.}~\bibnamefont {Shi}},\ }\bibfield  {title} {\bibinfo {title} {Anisotropic thermopower and planar {Nernst} effect in $\mathrm{Ga}_{1-x}\mathrm{Mn}_{x}\mathrm{As}$ ferromagnetic semiconductors},\ }\href@noop {} {\bibfield  {journal} {\bibinfo  {journal} {Phys. Rev. Lett.}\ }\textbf {\bibinfo {volume} {97}},\ \bibinfo {pages} {036601} (\bibinfo {year} {2006})}\BibitemShut {NoStop}%
\bibitem [{\citenamefont {Uchida}\ \emph {et~al.}(2015)\citenamefont {Uchida}, \citenamefont {Kikkawa}, \citenamefont {Seki}, \citenamefont {Oyake}, \citenamefont {Shiomi}, \citenamefont {Qiu}, \citenamefont {Takanashi},\ and\ \citenamefont {Saitoh}}]{saitoh_Nernst}%
  \BibitemOpen
  \bibfield  {author} {\bibinfo {author} {\bibfnamefont {K.-i.}\ \bibnamefont {Uchida}}, \bibinfo {author} {\bibfnamefont {T.}~\bibnamefont {Kikkawa}}, \bibinfo {author} {\bibfnamefont {T.}~\bibnamefont {Seki}}, \bibinfo {author} {\bibfnamefont {T.}~\bibnamefont {Oyake}}, \bibinfo {author} {\bibfnamefont {J.}~\bibnamefont {Shiomi}}, \bibinfo {author} {\bibfnamefont {Z.}~\bibnamefont {Qiu}}, \bibinfo {author} {\bibfnamefont {K.}~\bibnamefont {Takanashi}},\ and\ \bibinfo {author} {\bibfnamefont {E.}~\bibnamefont {Saitoh}},\ }\bibfield  {title} {\bibinfo {title} {Enhancement of anomalous {Nernst} effects in metallic multilayers free from proximity-induced magnetism},\ }\href@noop {} {\bibfield  {journal} {\bibinfo  {journal} {Phys. Rev. B}\ }\textbf {\bibinfo {volume} {92}},\ \bibinfo {pages} {094414} (\bibinfo {year} {2015})}\BibitemShut {NoStop}%
\bibitem [{\citenamefont {Dai}\ \emph {et~al.}(2026)\citenamefont {Dai}, \citenamefont {Wang}, \citenamefont {Wu}, \citenamefont {Jin}, \citenamefont {Hua}, \citenamefont {Liu}, \citenamefont {Lu}, \citenamefont {Zhang}, \citenamefont {Zhao}, \citenamefont {Yang}, \citenamefont {Liu}, \citenamefont {Ye}, \citenamefont {Lv}, \citenamefont {Liang}, \citenamefont {Wang}, \citenamefont {Hou}, \citenamefont {Gao}, \citenamefont {Shen}, \citenamefont {Tao}, \citenamefont {Si}, \citenamefont {Wu},\ and\ \citenamefont {Wang}}]{dkj_ipahe}%
  \BibitemOpen
  \bibfield  {author} {\bibinfo {author} {\bibfnamefont {K.}~\bibnamefont {Dai}}, \bibinfo {author} {\bibfnamefont {Z.}~\bibnamefont {Wang}}, \bibinfo {author} {\bibfnamefont {W.}~\bibnamefont {Wu}}, \bibinfo {author} {\bibfnamefont {F.}~\bibnamefont {Jin}}, \bibinfo {author} {\bibfnamefont {E.}~\bibnamefont {Hua}}, \bibinfo {author} {\bibfnamefont {N.}~\bibnamefont {Liu}}, \bibinfo {author} {\bibfnamefont {J.}~\bibnamefont {Lu}}, \bibinfo {author} {\bibfnamefont {J.}~\bibnamefont {Zhang}}, \bibinfo {author} {\bibfnamefont {Y.}~\bibnamefont {Zhao}}, \bibinfo {author} {\bibfnamefont {L.}~\bibnamefont {Yang}}, \bibinfo {author} {\bibfnamefont {K.}~\bibnamefont {Liu}}, \bibinfo {author} {\bibfnamefont {H.}~\bibnamefont {Ye}}, \bibinfo {author} {\bibfnamefont {Q.}~\bibnamefont {Lv}}, \bibinfo {author} {\bibfnamefont {Z.}~\bibnamefont {Liang}}, \bibinfo {author} {\bibfnamefont {A.}~\bibnamefont {Wang}}, \bibinfo {author} {\bibfnamefont {D.}~\bibnamefont {Hou}}, \bibinfo {author} {\bibfnamefont {Y.}~\bibnamefont {Gao}}, \bibinfo {author} {\bibfnamefont {S.}~\bibnamefont {Shen}}, \bibinfo {author} {\bibfnamefont {J.}~\bibnamefont {Tao}}, \bibinfo {author} {\bibfnamefont {L.}~\bibnamefont {Si}}, \bibinfo {author} {\bibfnamefont {W.}~\bibnamefont {Wu}},\ and\ \bibinfo {author} {\bibfnamefont {L.}~\bibnamefont {Wang}},\ }\bibfield  {title} {\bibinfo {title} {Symmetry-engineered and electrically tunable in-plane anomalous {Hall} effect in oxide heterostructures},\ }\href {https://arxiv.org/abs/2601.05462} {\bibfield  {journal} {\bibinfo  {journal} {\texttt{arXiv}}\ } (\bibinfo {year} {2026})}\BibitemShut {NoStop}%
\bibitem [{\citenamefont {Huang}\ \emph {et~al.}(2012)\citenamefont {Huang}, \citenamefont {Fan}, \citenamefont {Qu}, \citenamefont {Chen}, \citenamefont {Wang}, \citenamefont {Wu}, \citenamefont {Chen}, \citenamefont {Xiao},\ and\ \citenamefont {Chien}}]{RN30}%
  \BibitemOpen
  \bibfield  {author} {\bibinfo {author} {\bibfnamefont {S.~Y.}\ \bibnamefont {Huang}}, \bibinfo {author} {\bibfnamefont {X.}~\bibnamefont {Fan}}, \bibinfo {author} {\bibfnamefont {D.}~\bibnamefont {Qu}}, \bibinfo {author} {\bibfnamefont {Y.~P.}\ \bibnamefont {Chen}}, \bibinfo {author} {\bibfnamefont {W.~G.}\ \bibnamefont {Wang}}, \bibinfo {author} {\bibfnamefont {J.}~\bibnamefont {Wu}}, \bibinfo {author} {\bibfnamefont {T.~Y.}\ \bibnamefont {Chen}}, \bibinfo {author} {\bibfnamefont {J.~Q.}\ \bibnamefont {Xiao}},\ and\ \bibinfo {author} {\bibfnamefont {C.~L.}\ \bibnamefont {Chien}},\ }\bibfield  {title} {\bibinfo {title} {Transport magnetic proximity effects in platinum},\ }\href@noop {} {\bibfield  {journal} {\bibinfo  {journal} {Phys. Rev. Lett.}\ }\textbf {\bibinfo {volume} {109}} (\bibinfo {year} {2012})}\BibitemShut {NoStop}%
\bibitem [{\citenamefont {Kikkawa}\ \emph {et~al.}(2013)\citenamefont {Kikkawa}, \citenamefont {Uchida}, \citenamefont {Daimon}, \citenamefont {Shiomi}, \citenamefont {Adachi}, \citenamefont {Qiu}, \citenamefont {Hou}, \citenamefont {Jin}, \citenamefont {Maekawa},\ and\ \citenamefont {Saitoh}}]{RN28}%
  \BibitemOpen
  \bibfield  {author} {\bibinfo {author} {\bibfnamefont {T.}~\bibnamefont {Kikkawa}}, \bibinfo {author} {\bibfnamefont {K.}~\bibnamefont {Uchida}}, \bibinfo {author} {\bibfnamefont {S.}~\bibnamefont {Daimon}}, \bibinfo {author} {\bibfnamefont {Y.}~\bibnamefont {Shiomi}}, \bibinfo {author} {\bibfnamefont {H.}~\bibnamefont {Adachi}}, \bibinfo {author} {\bibfnamefont {Z.}~\bibnamefont {Qiu}}, \bibinfo {author} {\bibfnamefont {D.}~\bibnamefont {Hou}}, \bibinfo {author} {\bibfnamefont {X.~F.}\ \bibnamefont {Jin}}, \bibinfo {author} {\bibfnamefont {S.}~\bibnamefont {Maekawa}},\ and\ \bibinfo {author} {\bibfnamefont {E.}~\bibnamefont {Saitoh}},\ }\bibfield  {title} {\bibinfo {title} {Separation of longitudinal spin {Seebeck} effect from anomalous {Nernst} effect: Determination of origin of transverse thermoelectric voltage in metal/insulator junctions},\ }\href@noop {} {\bibfield  {journal} {\bibinfo  {journal} {Phys. Rev. B}\ }\textbf {\bibinfo {volume} {88}} (\bibinfo {year} {2013})}\BibitemShut {NoStop}%
\bibitem [{\citenamefont {Biswas}\ \emph {et~al.}(2025)\citenamefont {Biswas}, \citenamefont {Varshney},\ and\ \citenamefont {Agarwal}}]{pne_aa}%
  \BibitemOpen
  \bibfield  {author} {\bibinfo {author} {\bibfnamefont {R.}~\bibnamefont {Biswas}}, \bibinfo {author} {\bibfnamefont {H.}~\bibnamefont {Varshney}},\ and\ \bibinfo {author} {\bibfnamefont {A.}~\bibnamefont {Agarwal}},\ }\bibfield  {title} {\bibinfo {title} {Planar nernst effect from hidden band geometry in layered two-dimensional materials},\ }\href@noop {} {\bibfield  {journal} {\bibinfo  {journal} {Phys. Rev. B}\ }\textbf {\bibinfo {volume} {112}},\ \bibinfo {pages} {075420} (\bibinfo {year} {2025})}\BibitemShut {NoStop}%
\bibitem [{\citenamefont {Miyasato}\ \emph {et~al.}(2007)\citenamefont {Miyasato}, \citenamefont {Abe}, \citenamefont {Fujii}, \citenamefont {Asamitsu}, \citenamefont {Onoda}, \citenamefont {Onose}, \citenamefont {Nagaosa},\ and\ \citenamefont {Tokura}}]{RN34}%
  \BibitemOpen
  \bibfield  {author} {\bibinfo {author} {\bibfnamefont {T.}~\bibnamefont {Miyasato}}, \bibinfo {author} {\bibfnamefont {N.}~\bibnamefont {Abe}}, \bibinfo {author} {\bibfnamefont {T.}~\bibnamefont {Fujii}}, \bibinfo {author} {\bibfnamefont {A.}~\bibnamefont {Asamitsu}}, \bibinfo {author} {\bibfnamefont {S.}~\bibnamefont {Onoda}}, \bibinfo {author} {\bibfnamefont {Y.}~\bibnamefont {Onose}}, \bibinfo {author} {\bibfnamefont {N.}~\bibnamefont {Nagaosa}},\ and\ \bibinfo {author} {\bibfnamefont {Y.}~\bibnamefont {Tokura}},\ }\bibfield  {title} {\bibinfo {title} {Crossover behavior of the anomalous {Hall} effect and anomalous {Nernst} effect in itinerant ferromagnets},\ }\href@noop {} {\bibfield  {journal} {\bibinfo  {journal} {Phys. Rev. Lett.}\ }\textbf {\bibinfo {volume} {99}} (\bibinfo {year} {2007})}\BibitemShut {NoStop}%
\bibitem [{\citenamefont {Jonson}\ and\ \citenamefont {Mahan}(1980)}]{RN35}%
  \BibitemOpen
  \bibfield  {author} {\bibinfo {author} {\bibfnamefont {M.}~\bibnamefont {Jonson}}\ and\ \bibinfo {author} {\bibfnamefont {G.~D.}\ \bibnamefont {Mahan}},\ }\bibfield  {title} {\bibinfo {title} {{Mott} formula for the thermopower and the {Wiedemann}-{Franz} law},\ }\href@noop {} {\bibfield  {journal} {\bibinfo  {journal} {Phys. Rev. B}\ }\textbf {\bibinfo {volume} {21}},\ \bibinfo {pages} {4223} (\bibinfo {year} {1980})}\BibitemShut {NoStop}%
\bibitem [{\citenamefont {Pu}\ \emph {et~al.}(2008)\citenamefont {Pu}, \citenamefont {Chiba}, \citenamefont {Matsukura}, \citenamefont {Ohno},\ and\ \citenamefont {Shi}}]{shijing_mott}%
  \BibitemOpen
  \bibfield  {author} {\bibinfo {author} {\bibfnamefont {Y.}~\bibnamefont {Pu}}, \bibinfo {author} {\bibfnamefont {D.}~\bibnamefont {Chiba}}, \bibinfo {author} {\bibfnamefont {F.}~\bibnamefont {Matsukura}}, \bibinfo {author} {\bibfnamefont {H.}~\bibnamefont {Ohno}},\ and\ \bibinfo {author} {\bibfnamefont {J.}~\bibnamefont {Shi}},\ }\bibfield  {title} {\bibinfo {title} {Mott relation for anomalous {Hall} and {Nernst} effects in $\mathrm{Ga}_{1-x}\mathrm{Mn}_{x}\mathrm{As}$ ferromagnetic semiconductors},\ }\href@noop {} {\bibfield  {journal} {\bibinfo  {journal} {Phys. Rev. Lett.}\ }\textbf {\bibinfo {volume} {101}},\ \bibinfo {pages} {117208} (\bibinfo {year} {2008})}\BibitemShut {NoStop}%
\bibitem [{\citenamefont {Szmaja}(2000)}]{szmaja2000domains}%
  \BibitemOpen
  \bibfield  {author} {\bibinfo {author} {\bibfnamefont {W.}~\bibnamefont {Szmaja}},\ }\bibfield  {title} {\bibinfo {title} {Studies of the surface domain structure of cobalt monocrystals by the {SEM} type-i magnetic contrast and {Bitter} colloid method},\ }\href {https://doi.org/10.1016/S0304-8853(00)00456-X} {\bibfield  {journal} {\bibinfo  {journal} {J. Magn. Magn. Mater.}\ }\textbf {\bibinfo {volume} {219}},\ \bibinfo {pages} {281} (\bibinfo {year} {2000})}\BibitemShut {NoStop}%
\bibitem [{\citenamefont {Liu}\ \emph {et~al.}(2025)\citenamefont {Liu}, \citenamefont {Wei}, \citenamefont {Peng}, \citenamefont {Hou}, \citenamefont {Gao},\ and\ \citenamefont {Niu}}]{prx_liu}%
  \BibitemOpen
  \bibfield  {author} {\bibinfo {author} {\bibfnamefont {Z.}~\bibnamefont {Liu}}, \bibinfo {author} {\bibfnamefont {M.}~\bibnamefont {Wei}}, \bibinfo {author} {\bibfnamefont {W.}~\bibnamefont {Peng}}, \bibinfo {author} {\bibfnamefont {D.}~\bibnamefont {Hou}}, \bibinfo {author} {\bibfnamefont {Y.}~\bibnamefont {Gao}},\ and\ \bibinfo {author} {\bibfnamefont {Q.}~\bibnamefont {Niu}},\ }\bibfield  {title} {\bibinfo {title} {Multipolar anisotropy in anomalous {Hall} effect from spin-group symmetry breaking},\ }\href@noop {} {\bibfield  {journal} {\bibinfo  {journal} {Phys. Rev. X}\ }\textbf {\bibinfo {volume} {15}},\ \bibinfo {pages} {031006} (\bibinfo {year} {2025})}\BibitemShut {NoStop}%
\bibitem [{\citenamefont {Yoneda}\ \emph {et~al.}(2026)\citenamefont {Yoneda}, \citenamefont {Nishihaya}, \citenamefont {Kriener}, \citenamefont {Kaminakamura}, \citenamefont {Jiang}, \citenamefont {Tezuka}, \citenamefont {Murakami}, \citenamefont {Arita}, \citenamefont {Ishizuka},\ and\ \citenamefont {Uchida}}]{yoneda2026ipane}%
  \BibitemOpen
  \bibfield  {author} {\bibinfo {author} {\bibfnamefont {T.}~\bibnamefont {Yoneda}}, \bibinfo {author} {\bibfnamefont {S.}~\bibnamefont {Nishihaya}}, \bibinfo {author} {\bibfnamefont {M.}~\bibnamefont {Kriener}}, \bibinfo {author} {\bibfnamefont {H.}~\bibnamefont {Kaminakamura}}, \bibinfo {author} {\bibfnamefont {M.-C.}\ \bibnamefont {Jiang}}, \bibinfo {author} {\bibfnamefont {N.}~\bibnamefont {Tezuka}}, \bibinfo {author} {\bibfnamefont {Y.}~\bibnamefont {Murakami}}, \bibinfo {author} {\bibfnamefont {R.}~\bibnamefont {Arita}}, \bibinfo {author} {\bibfnamefont {H.}~\bibnamefont {Ishizuka}},\ and\ \bibinfo {author} {\bibfnamefont {M.}~\bibnamefont {Uchida}},\ }\href {https://doi.org/10.48550/arXiv.2608.14060} {\bibinfo {title} {Observation of in-plane anomalous {Nernst} effect}} (\bibinfo {year} {2026}),\ \Eprint {https://arxiv.org/abs/2608.14060} {arXiv:2608.14060 [cond-mat.str-el]} \BibitemShut {NoStop}%
\end{thebibliography}%

\end{document}